%% file: main-Part-II.tex
\documentclass[journal]{IEEEtran}
\usepackage[english]{babel} 	
\usepackage{amssymb}
\usepackage{amsmath}
\usepackage{txfonts}
\usepackage{mathdots}
\usepackage[classicReIm]{kpfonts}
\usepackage{graphicx}
\graphicspath{{figures/}}
\usepackage[table]{xcolor}
\usepackage{setspace}
\usepackage{times}
\usepackage{fancyhdr} 
\usepackage{scrextend}
\usepackage{xurl}
\usepackage[breaklinks=true]{hyperref}
\usepackage{enumitem}
\usepackage{indentfirst}

\usepackage{siunitx}
\DeclareSIUnit{\none}{-} 
\DeclareSIUnit{\bar}{bar} 
\definecolor{RWTH_Blue_1}{rgb}{0.00000,0.32941,0.62353}
\definecolor{RWTH_Gray_2}{rgb}{0.39216,0.39608,0.40392}
\definecolor{RWTH_Red_1}{rgb}{0.80000,0.02745,0.11765}
\usepackage{booktabs}
\usepackage{multirow}
\usepackage{array}
\usepackage[acronym,nonumberlist,nogroupskip,nopostdot]{glossaries}\glsdisablehyper
\usepackage{pgfplots} 
\pgfplotsset{compat=newest}
\usepackage{tikz}
\usetikzlibrary{positioning}
\usetikzlibrary{arrows,shapes,backgrounds,positioning,plotmarks}
\usetikzlibrary{calc}
\usepackage{svg}
\usepackage{optidef}
\usepackage{bm}
\usepackage{scalefnt}
\usepackage[labelformat=simple]{subcaption}

\usepackage{upgreek}
\usepackage{float}
\usepackage{makecell}
\usepackage{pifont}
\usepackage{soul}
\usepackage[percent]{overpic}
\usepackage{circuitikz}

\newcommand{\V}[1]{\boldsymbol{#1}} 
\newcommand{\M}[1]{\mathbf{#1}} 

\newcommand{\plotpercent}[1]{{\fontsize{9}{9}\selectfont #1}}

\ifCLASSINFOpdf
\else
\fi
\begin{document}
\bstctlcite{BSTcontrol}

\newacronym{1d}{1D}{one-dimensional}
\newacronym{2dof}{2DoF}{two-degree-of-freedom}
\newacronym{ac}{AC}{air conditioning}
\newacronym{acac}{ACAC}{Aachen accelerated stress test}
\newacronym{acl}{ACL}{anode catalyst layer}
\newacronym[plural=BEVs, longplural=battery electric vehicles]{bev}{BEV}{battery electric vehicle}
\newacronym{bop}{BoP}{balance of plant}
\newacronym[plural=CLs, longplural=catalyst layers]{cl}{CL}{catalyst layer}
\newacronym{ccl}{CCL}{cathode catalyst layer}
\newacronym{co2}{CO\textsubscript{2}}{carbon dioxide}
\newacronym{cvmu}{CVMU}{cell voltage monitoring unit}
\newacronym{ecu}{ECU}{electronic control unit}
\newacronym{ekf}{EKF}{extended Kalman filter}
\newacronym[plural=EMSs, longplural=energy management strategies]{ems}{EMS}{energy management strategy}
\newacronym{eod}{EOD}{electro-osmotic drag}
\newacronym[plural=FCs, longplural=fuel cells]{fc}{FC}{fuel cell}
\newacronym[plural=FCEVs, longplural=fuel cell electric vehicles]{fcev}{FCEV}{fuel cell electric vehicle}
\newacronym[plural=GDLs, longplural=gas diffusion layers]{gdl}{GDL}{gas diffusion layer}
\newacronym{h2}{H\textsubscript{2}}{hydrogen}
\newacronym{h2o}{H\textsubscript{2}O}{water}
\newacronym{hil}{HiL}{Hardware-in-the-Loop}
\newacronym{hor}{HOR}{hydrogen oxidation reaction}
\newacronym{hrb}{HRB}{hydrogen recirculation blower}
\newacronym{hv}{HV}{high-voltage}
\newacronym{icac}{iCAC}{indirect charge air cooler}
\newacronym{igpc}{IGPC}{implicit generalized predictive control}
\newacronym{kkt}{KKT}{Karush-Kuhn-Tucker}
\newacronym{lh}{LH}{long haul}
\newacronym{lmpc}{LMPC}{linear MPC}
\newacronym{ltv}{LTVMPC}{linear time-varying MPC}
\newacronym[plural=MEAs, longplural=membrane electrode assemblies]{mea}{MEA}{membrane electrode assembly}
\newacronym{mae}{MAE}{mean absolute error}
\newacronym{miptems}{MIPTEMS}{Mutually-Informed Predictive Thermal-Energy Management Strategy}
\newacronym{mse}{MSE}{mean squared error}
\newacronym{mpc}{MPC}{model predictive control}
\newacronym[plural=MPLs, longplural=microporous layers]{mpl}{MPL}{microporous layer}
\newacronym[plural=NEVs, longplural=new energy vehicles]{nev}{NEV}{new energy vehicle}
\newacronym{n2}{N\textsubscript{2}}{nitrogen}
\newacronym[plural=NLPs, longplural=nonlinear programs]{nlp}{NLP}{nonlinear program}
\newacronym{nmpc}{NMPC}{nonlinear MPC}
\newacronym{o2}{O\textsubscript{2}}{oxygen}
\newacronym{ocp}{OCP}{optimal control problem}
\newacronym{ocv}{OCV}{open-circuit voltage}
\newacronym[plural=ODEs, longplural=ordinary differential equations]{ode}{ODE}{ordinary differential equation}
\newacronym{orr}{ORR}{oxygen reduction reaction}
\newacronym{pem}{PEM}{proton-exchange membrane}
\newacronym[plural=PEMFCs, longplural=proton-exchange membrane fuel cells]{pemfc}{PEMFC}{proton-exchange membrane fuel cell}
\newacronym[plural=PHEVs, longplural=plug-in hybrid electric vehicles]{phev}{PHEV}{plug-in hybrid electric vehicle}
\newacronym{qp}{QP}{quadratic program}
\newacronym{rcp}{RCP}{rapid control prototyping}
\newacronym{rmse}{RMSE}{root mean squared error}
\newacronym{rti}{RTI}{real-time iteration}
\newacronym{siso}{SISO}{single-input single-output}
\newacronym{soc}{SoC}{state of charge}
\newacronym{sqp}{SQP}{sequential quadratic programming}
\newacronym{tme}{TME}{Chair of Thermodynamics of Mobile Energy Conversion Systems}
\newacronym[plural=TMSs, longplural=thermal management strategies]{tms}{TMS}{thermal management strategy}
\newacronym{tscs}{TSCS}{test stand control system}
\newacronym{vecto}{VECTO}{Vehicle Energy Consumption Calculation Tool}

%

\renewcommand{\thesection}{\arabic{section}}
\renewcommand{\thesubsection}{\thesection.\arabic{subsection}}
\renewcommand{\thesubsubsection}{\thesubsection.\arabic{subsubsection}}
\setcounter{secnumdepth}{3}
\renewcommand{\thesubsectiondis}{\thesubsection}
\renewcommand{\thesubsubsectiondis}{\thesubsubsection}
\renewcommand{\thetable}{\arabic{table}}
\renewcommand{\figurename}{Figure}\renewcommand{\tablename}{Table}

\title{Energy and Thermal Management for Fuel Cell Electric Trucks -- Part II: Evaluation of Predictive Coupling}
\author{Nikolai~Weber, Felix~Kleinheinz, Markus~Auer, Maximilian~Basler, and~Heike~Vallery%
\thanks{\textbf{\textit{Author's version.}} This is the author's version of Part~II of a two-part article published in \textit{atp magazin}, vol. 68, no. 10/2026, pp. 68--75, DOI: \href{https://doi.org/10.17560/atp.v68i10.2866}{10.17560/atp.v68i10.2866} (Part~I) and vol. 68, no. 11--12/2026, pp. 87-94, DOI:  \href{https://doi.org/10.17560/atp.v68i11-12.2867}{10.17560/atp.v68i11-12.2867} (Part~II). The published article may differ from this version.
Please cite the published article: N. Weber, F. Kleinheinz, M. Auer, M. Basler, and H. Vallery, ``Energy and Thermal Management for Fuel Cell Electric Trucks -- Part II: Evaluation of Predictive Coupling'', \textit{atp magazin}, vol. 68, no. 11--12/2026, pp. 87--94, 2026. DOI: \href{https://doi.org/10.17560/atp.v68i11-12.2867}{10.17560/atp.v68i11-12.2867}.}%
\thanks{N.~Weber, M.~Basler, and H.~Vallery are with the Institute of Automatic Control, RWTH Aachen University, Aachen, Germany.}%
\thanks{F.~Kleinheinz and M.~Auer are with MAHLE International GmbH, Stuttgart, Germany.}}
\markboth{Author's version of an article published in atp magazin, no. 11-12/2026. Please cite the published article.}{Weber et al.: Energy and Thermal Management for Fuel Cell Electric Trucks -- Part II: Evaluation of Predictive Coupling}
\maketitle

\begin{abstract}
In fuel cell electric trucks, energy and thermal management are strongly coupled through fuel cell power, their waste heat, and thermal auxiliary loads. Part~II of this two-part contribution evaluates the Mutually-Informed Predictive Thermal-Energy Management Strategy (MIPTEMS) introduced in Part~I (published in atp magazin 10/2026). It coordinates separate predictive strategies through bidirectional exchange of predicted trajectories. In VECTO simulations, MIPTEMS reduces hydrogen consumption by up to \SI{14.4}{\percent} compared with a conventional strategy, improves thermal tracking, and shows real-time potential with a maximum computation time of \SI{22}{\milli\second} at a \SI{200}{\milli\second} sampling time.
\end{abstract}

\Gls{fc} electric heavy-duty trucks require coordinated management of electrical power flows and thermal loads. The \gls{ems} determines the power split between the \gls{fc} systems and the battery, while the \gls{tms} regulates the thermal operating conditions of the \gls{fc} systems through active cooling. Both management tasks are strongly coupled: the requested \gls{fc} power determines the generated waste heat, whereas the cooling actuators represent electrical loads which affect the vehicle power balance and hydrogen consumption~\cite{najmi_thermal_2025}. Under thermally demanding operating conditions, limited heat rejection can additionally constrain the admissible \gls{fc} power~\cite{bosserVerifiedPEMFCHeavyduty2025}.

Part~I~\cite{weberatp1} of this two-part contribution formulates this coupled energy and thermal management problem for a representative dual-stack \gls{fc} electric heavy-duty truck and introduces the \gls{miptems}. The considered powertrain comprises two \gls{fc} systems and a traction battery connected to the \gls{hv} bus. The thermal system maintains the \gls{fc} operating temperatures through a high-temperature cooling circuit with an actively controlled radiator fan and coolant pump. Based on control-oriented models of the electrical and thermal system dynamics, Part~I formulates separate predictive \gls{ems} and \gls{tms} optimization problems and couples them by exchanging predicted trajectories.

The predictive \gls{ems} determines the requested powers of the two \gls{fc} stacks, $P_\mathrm{FC1}$ and $P_\mathrm{FC2}$, while balancing battery \gls{soc} tracking and efficient \gls{fc} operation. Its control input is therefore
\begin{equation}
    \V{u}_\mathrm{EMS}
    =
    \V{P}_\mathrm{FC}
    =
    \left[
    P_\mathrm{FC1}
    \quad
    P_\mathrm{FC2}
    \right]^\top.
\end{equation}
The predictive \gls{tms} regulates the \gls{fc} inlet temperature $T_\mathrm{FC,in}$ and the temperature spread across the \glspl{fc}, $\Delta T_\mathrm{FC}$, while considering the electrical power required for cooling. In addition, the \gls{fc} temperatures $T_\mathrm{FC1}$ and $T_\mathrm{FC2}$ are constrained to remain below \SI{87}{\celsius}. Its control input is
\begin{equation}
    \V{u}_\mathrm{TMS}
    =
    \left[
    n_\mathrm{fan}
    \quad
    \dot{m}_\mathrm{pump}
    \right]^\top,
\end{equation}
where $n_\mathrm{fan}$ denotes the radiator-fan speed and $\dot{m}_\mathrm{pump}$ the coolant-pump mass flow. Both predictive strategies receive the measured vehicle states and available route information, summarized by $\V{y}_\mathrm{m}$.

\begin{figure}[!ht]
    \centering
    {%
    \fontsize{10}{11}\selectfont
    \def\svgwidth{0.85\linewidth}
    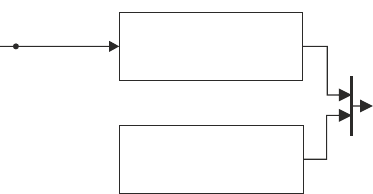%
    }%
    \caption{Information exchange and coupling structure of the \gls{miptems}, reproduced from Part~I~\cite{weberatp1}.}
    \label{fig:controlstructure_new}
\end{figure}

Rather than combining both management tasks in a monolithic optimization problem, \gls{miptems} coordinates the two predictive strategies through the bidirectional exchange of predicted trajectories (Fig.~\ref{fig:controlstructure_new}). The \gls{ems} provides the predicted \gls{fc} power trajectories $\V{P}_\mathrm{FC1}^\mathrm{pred}$ and $\V{P}_\mathrm{FC2}^\mathrm{pred}$ over the prediction horizon to the \gls{tms}. This enables the \gls{tms} to anticipate the thermal loads resulting from future power-split decisions. In return, the \gls{tms} provides the predicted electrical powers of the radiator fan and coolant pump, $\V{P}_\mathrm{fan}^\mathrm{pred}$ and $\V{P}_\mathrm{pump}^\mathrm{pred}$, to the \gls{ems}. The \gls{ems} can therefore account for future thermal auxiliary demand when determining the \gls{fc} power split. The resulting optimal control inputs, $\V{u}_\mathrm{EMS}^*$ and $\V{u}_\mathrm{TMS}^*$, are applied to the vehicle. This bidirectional predictive exchange constitutes the central coupling mechanism of \gls{miptems}~\cite{weberatp1}.

Part~II evaluates the proposed \gls{miptems} in a high-fidelity vehicle simulation. The following section first introduces the simulation environment, the conventional and literature-derived reference strategies, and the metrics used to assess corrected hydrogen consumption, battery utilization, thermal tracking, and constraint compliance. Section~\ref{sec:3_Results} then presents the simulation results under different ambient conditions and investigates the influence of route-preview availability and objective weighting. Finally, Section~\ref{sec:4_Discussion} discusses the resulting energy and thermal management behavior, the computational effort and practical relevance of the proposed strategy, as well as the limitations of the present study.
\section{Simulation Study Setup}\label{subsec:Sim}

\begin{figure}[!ht]
    \centering
    \begin{subfigure}[b]{1\linewidth}
        \centering
        {%
        \fontsize{10}{11}\selectfont
        \def\svgwidth{0.85\linewidth}
        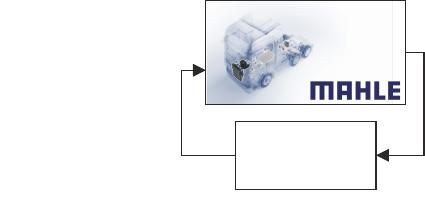%
        }%
        \caption{}
        \label{fig:sim}
    \end{subfigure}
    \begin{subfigure}[b]{1\linewidth}
        \centering
        {%
        \fontsize{10}{11}\selectfont
        \def\svgwidth{1\linewidth}
        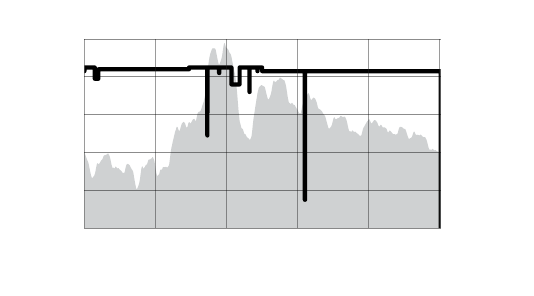%
        }%
        \caption{}
        \label{fig:LH}
    \end{subfigure}
    \caption{\subref{fig:sim} Overview of the simulation environment and \subref{fig:LH} the drive cycle profile of the \gls{vecto} \gls{lh} used for the evaluation.}
    \label{fig:simulation}
\end{figure}

For the study, we set up a simulation environment in \textsc{Matlab}\textsuperscript{\textregistered} Simulink\textsuperscript{\texttrademark} (Fig.~\ref{fig:sim}), in which a high-fidelity truck simulation model, provided by \textit{MAHLE International GmbH}, serves as plant. 
{Accordingly, all results presented in this study are exclusively simulation-based and do not constitute experimental or vehicle-level validation.}

{The \gls{miptems} implementation uses generated C code and is integrated into Simulink\textsuperscript{\texttrademark} via code-generation-compatible S-functions, supporting target-specific compilation for embedded real-time hardware. Both \glspl{nlp} are solved using the \gls{sqp} method. CasADi~\cite{andersson_casadi_2019} computes the required sensitivities and generates the corresponding C functions, while the active-set solver \texttt{mpcActiveSetSolver()}~\cite{mathworksinc_model_2024} solves the \gls{qp} arising in each \gls{sqp} iteration.}

The \gls{miptems} receives the measured vehicle states and available route-preview information~$\V{y}_\mathrm{m}$ and provides the combined control inputs
\begin{equation}
    \V{u} = \left[{\V{u}_\mathrm{EMS}^*}^\top\,\,{\V{u}_\mathrm{TMS}^*}^\top\right]^\top
\end{equation}
 to the plant model.
For the predictive \gls{ems} and \gls{tms} within \gls{miptems}, the sampling time is set to $t_s=\SI{0.2}{\second}$ and the prediction horizon length to $N=270$, resulting in a prediction horizon of \SI{54}{\second}.

We use the \gls{vecto} \gls{lh} cycle~\cite{climaFrameworkContractCLIMAC2}, which covers a trip length of \SI{100}{\kilo\meter} and a total stop time of \SI{67}{\second}, with different ambient temperatures of approx. \SI{20}{\celsius} and \SI{40}{\celsius}. The corresponding driving-cycle inputs to the plant are summarized by~$\V{r}$ and comprise the target vehicle velocity and road elevation profile. Fig.~\ref{fig:LH} shows both profiles, with the stops indicated by vertical dashed lines.
{For the nominal simulations, future route information is provided to \gls{miptems} over the complete prediction horizon.}

{To benchmark the proposed \gls{miptems}, we compare it with two reference strategies under identical driving and ambient conditions: a conventional decoupled strategy and a literature-derived predictive benchmark.}

The conventional rule-based \gls{ems} allocates the required power equally to the two \glspl{fc}. The total demanded power is the sum of the current power demands of all loads connected to the \gls{hv} bus. To support \gls{soc} regulation, the strategy further adds a corrective term that depends on the current \gls{soc}.
Independent of the \gls{ems}, the \gls{tms} regulates $T_\mathrm{FC,in}$ by means of a PID controller acting on the fan speed and using the coolant control valve. In addition, it controls the temperature spread $\Delta T_\mathrm{FC}$ using a PID controller in combination with a characteristic map of the coolant pump mass flow (see Fig.~1(b) in~\cite{weberatp1}). 
The two strategies do not exchange any information or process any route information.

{As a predictive reference, we construct a literature-derived unidirectional benchmark by combining adapted predictive-control concepts from Fu \textit{et al.}~\cite{fuModelPredictiveControl2025} and Varlese \textit{et al.}~\cite{varlesePredictiveFuelCell2025}. The \gls{ems} adopts the equivalent-consumption objective and thermal terms of~\cite{fuModelPredictiveControl2025}, while the present nonlinear dual-stack model and \gls{sqp} solution method are retained. The available route preview replaces the original speed-prediction module, and measured thermal states are held constant over the \SI{3}{\second} prediction horizon. The \gls{tms} adopts the temperature-tracking and actuator-effort objectives of~\cite{varlesePredictiveFuelCell2025}, using a \SI{35}{\second} prediction horizon and a sampling time of \SI{1}{\second}. Predicted \gls{fc} power trajectories are transferred from the \gls{ems} to the \gls{tms}, whereas no predicted thermal auxiliary-load trajectories are returned to the \gls{ems}. The benchmark therefore provides unidirectional predictive information exchange from \gls{ems} to \gls{tms}.}

For the evaluation, we use the corrected hydrogen consumption $m_\mathrm{H\textsubscript{2}}^\mathrm{corr}$ as the primary energy-related key performance indicator. This metric accounts for differences in battery usage over the evaluation interval, ensuring that strategies with different initial and terminal \gls{soc} values remain comparable. The correction is computed analogously to the approach proposed in~\cite{ferrara_energy_2021}.
In addition, we assess the thermal control performance by means of the \gls{mae} of $\Delta T_\mathrm{FC}$ and $T_\mathrm{FC,in}$ from their reference.
These metrics quantify how accurately the \gls{tms} tracks the desired thermal operating conditions, thereby characterizing the quality of thermal management.
We further report the \gls{mae} of the battery \gls{soc} from its reference. We use the \gls{soc} deviation to characterize battery utilization, while we assess overall performance primarily based on corrected hydrogen consumption, thermal tracking quality, and constraint compliance. The maximum \gls{fc} temperature is defined as
$T_\mathrm{FC,max}=\max\{T_\mathrm{FC1},T_\mathrm{FC2}\}$.

For the evaluation, we explicitly exclude the first \SI{1000}{\second} of the drive cycle, which includes the system warm-up phase, since the objective of this study is to assess supervisory control performance under thermally established, operationally relevant \gls{lh} driving conditions rather than during start-up transients.

The nominal objective weights are empirically calibrated in closed-loop simulations to balance \gls{soc} tracking against \gls{fc} efficiency in the \gls{ems} and thermal tracking against auxiliary power in the \gls{tms}. Table~\ref{tab:weights} summarizes the nominal parametrization. Here, $\M{I}_2\in\mathbb{R}^{2\times2}$ denotes the identity matrix, while $\M{S}_\mathrm{P}$ and $\M{S}_\mathrm{T}$ denote the input rate-of-change penalty matrices of the predictive \gls{ems} and \gls{tms}, respectively.

\begin{table}[ht!]
\centering
\caption{Nominal weighting parameters of the \gls{miptems}.}
\begin{tabular}{l l c l}
\toprule
Strategy & Weight & Nominal value & Objective \\
\midrule
\gls{ems} & $Q_\mathrm{SoC}$ & $60^2$ & \gls{soc} tracking \\
           & $Q_\eta$ & $126^2$ & \gls{fc} efficiency \\
           & $\M{S}_\mathrm{P}$ & $500^2\M{I}_2$ & \makecell[l]{\gls{fc} power\\rate of change} \\
\addlinespace
\gls{tms} & $Q_{\Delta T}$ & $10^2$ & $\Delta T_\mathrm{FC}$ tracking \\
           & $Q_T$ & $10^2$ & $T_\mathrm{FC,in}$ tracking \\
           & $Q_P$ & $1$ & \makecell[l]{Thermal auxiliary\\power} \\
           & $\M{S}_\mathrm{T}$ & $\M{I}_2$ & \makecell[l]{Thermal-input rate\\of change} \\
\bottomrule
\end{tabular}
\label{tab:weights}
\end{table}

In addition to the nominal strategy comparison, two one-factor-at-a-time sensitivity sweeps of the normalized trade-off factors $\rho_i$, with $i\in\{\mathrm{EMS},\mathrm{TMS}\}$, are performed for the thermally demanding \SI{40}{\celsius} case. The factors are varied according to $\rho_i\in\{0.25,0.5,1,2,4\}$, where $\rho_i=1$ represents the nominal \gls{miptems} parametrization summarized in Table~\ref{tab:weights}. During the \gls{ems} sweep, $\rho_\mathrm{TMS}$ is held at unity, and vice versa.

Increasing $\rho_\mathrm{EMS}$ shifts the trade-off from \gls{fc} efficiency toward \gls{soc} tracking by scaling the nominal weights $Q_\mathrm{SoC}$ and $Q_\eta$ by ${\rho_\mathrm{EMS}}$ and $1/{\rho_\mathrm{EMS}}$, respectively. Increasing $\rho_\mathrm{TMS}$ shifts the trade-off from thermal auxiliary power toward thermal tracking by scaling the nominal weights $Q_{\Delta T}$ and $Q_T$ by ${\rho_\mathrm{TMS}}$ and $Q_P$ by $1/{\rho_\mathrm{TMS}}$. All remaining objective weights and strategy parameters are kept at their nominal values. All cases use the same \gls{lh} cycle, route-preview information, and evaluation interval.

{To assess the dependence of \gls{miptems} on route-preview availability, an additional analysis without route preview is performed. In this case, no future route information is provided. Instead, the currently available route variables are held constant over the prediction horizon. All strategy parameters and the bidirectional trajectory exchange between \gls{ems} and \gls{tms} remain unchanged.}
\section{Results}\label{sec:3_Results}

\begin{figure*}[!ht]
    \centering
    {%
    \fontsize{10}{11}\selectfont
    \def\svgwidth{1\textwidth}
    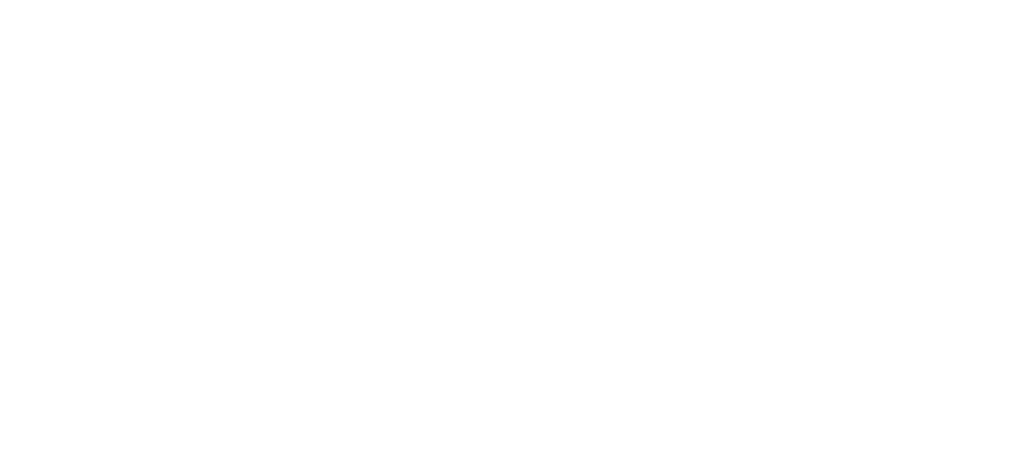%
    }%
    \caption{{Simulation results comparing the conventional strategy (Conv.), the literature-derived unidirectional benchmark (Lit.) based on~\cite{fuModelPredictiveControl2025} and~\cite{varlesePredictiveFuelCell2025}, and \gls{miptems} for a \SI{1000}{\second} excerpt of the \gls{vecto} \gls{lh} cycle at \SI{20}{\celsius}. The top row shows the controlled variables and their reference trajectories, the bottom row shows the corresponding control inputs. Constraints are indicated by red dashed lines and reference trajectories by dash-dotted lines.}}
    \label{fig:simOverview20}
\end{figure*}

Fig.~\ref{fig:simOverview20} shows the simulation results for a \SI{1000}{\second} excerpt of the \gls{lh} cycle at an ambient temperature of \SI{20}{\celsius}. The top row shows the trajectories of the controlled variables $SoC$, $\Delta T_\mathrm{FC}$, and $T_\mathrm{FC,in}$ together with their reference values. The bottom row shows the corresponding control-input trajectories and their constraints.

\begin{figure*}[!ht]
    \centering
    {%
    \fontsize{10}{11}\selectfont
    \def\svgwidth{1\textwidth}
    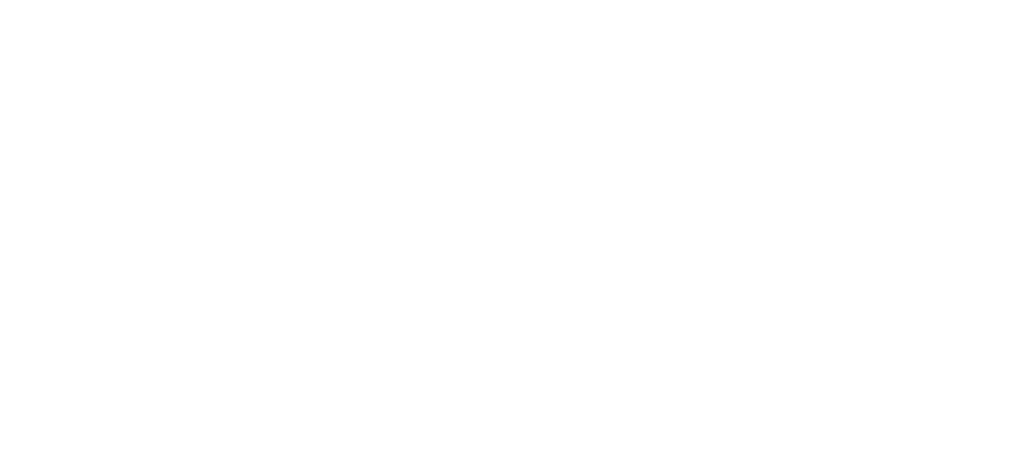%
    }%
    \caption{{Simulation results comparing the conventional strategy (Conv.), the literature-derived unidirectional benchmark (Lit.) based on~\cite{fuModelPredictiveControl2025} and~\cite{varlesePredictiveFuelCell2025}, and \gls{miptems} for a \SI{1000}{\second} excerpt of the \gls{vecto} \gls{lh} cycle at \SI{40}{\celsius}. The top row shows the controlled variables and their reference trajectories, the bottom row shows the corresponding control inputs. Constraints are indicated by red dashed lines and reference trajectories by dash-dotted lines.}}
    \label{fig:simOverview40}
\end{figure*}

Fig.~\ref{fig:simOverview40} presents the corresponding results for an ambient temperature of \SI{40}{\celsius} in the same format.

Tab.~\ref{tab:Res} reports the results for $m_\mathrm{H\textsubscript{2}}^\mathrm{corr}$, $SoC$, $\Delta T_\mathrm{FC}$, and $T_\mathrm{FC,in}$ at ambient temperatures of \SI{20}{\celsius} and \SI{40}{\celsius} for the evaluation interval of the \gls{lh} cycle. In addition, the table reports the relative changes with respect to the conventional strategy for each metric.

\begin{table*}[!t]
\centering
\caption{{Results for \gls{lh} (excluding \SI{1000}{\second} warm-up phase) at (a)~\SI{20}{\celsius} and (b)~\SI{40}{\celsius}. Values in parentheses denote the relative change with respect to the conventional strategy.}}
\normalsize
\setlength{\tabcolsep}{2.5pt}
\begin{tabular}{l c c c c c c}
\toprule
& \multicolumn{3}{l}{(a)~\SI{20}{\celsius}} & \multicolumn{3}{l}{(b)~\SI{40}{\celsius}} \\
& Conv. & Lit. & MIPTEMS & Conv. & Lit. & MIPTEMS \\
\midrule\addlinespace[0.5ex]
$m_\mathrm{H\textsubscript{2}}^\mathrm{corr}\,/\,\si{\kilogram}$ 
& 6.69 
& 6.50\,(\SI{-2.8}{\percent})
& 6.36\,(\SI{-4.9}{\percent}) 
& 7.81 
& 7.03\,(\SI{-9.9}{\percent})
& 6.68\,(\SI{-14.4}{\percent}) \\

$\mathrm{MAE}\left(\mathrm{SoC}\right)\,/\,\si{\percent}$ 
& 2.21 
& 2.91\,(+\SI{31.7}{\percent})
& 4.89\,(+\SI{121.3}{\percent}) 
& 3.24 
& 3.73\,(+\SI{15.1}{\percent})
& 5.22\,(+\SI{61.1}{\percent}) \\

$\mathrm{MAE}\left(\Delta T_\mathrm{FC}\right)\,/\,\si{\kelvin}$ 
& 1.39 
& 1.08\,(\SI{-22.3}{\percent})
& 0.27\,(\SI{-80.6}{\percent}) 
& 1.35 
& 0.83\,(\SI{-38.5}{\percent})
& 0.34\,(\SI{-74.8}{\percent}) \\

$\mathrm{MAE}\left(T_\mathrm{FC,in}\right)\,/\,\si{\kelvin}$ 
& 5.15 
& 3.67\,(\SI{-28.7}{\percent})
& 1.91\,(\SI{-62.9}{\percent}) 
& 4.84 
& 0.98\,(\SI{-79.8}{\percent})
& 1.00\,(\SI{-79.3}{\percent}) \\
\addlinespace[0.5ex]\bottomrule
\multicolumn{7}{l}{Conv.:\,Conventional.\quad Lit.:\,Literature-derived unidirectional benchmark~\cite{fuModelPredictiveControl2025,varlesePredictiveFuelCell2025}.}
\end{tabular}
\label{tab:Res}
\end{table*}
 
Table~\ref{tab:elecWork} reports the electrical work of the \gls{fc} \gls{bop}, the thermal system, and the battery losses.

\begin{table*}[!t]
\centering
\caption{{Electrical work and losses of selected auxiliary subsystems for \gls{lh} (excluding \SI{1000}{\second} warm-up phase) at (a)~\SI{20}{\celsius} and (b)~\SI{40}{\celsius}. Values in parentheses denote the relative change with respect to the conventional strategy.}}
\normalsize
\setlength{\tabcolsep}{2.5pt}
\begin{tabular}{l c c c c c c}
\toprule
& \multicolumn{3}{l}{(a)~\SI{20}{\celsius}} & \multicolumn{3}{l}{(b)~\SI{40}{\celsius}} \\
& Conv. & Lit. & MIPTEMS & Conv. & Lit.& MIPTEMS \\
\midrule\addlinespace[0.5ex]

\Gls{fc} \gls{bop} / $\si{\kilo\watt\hour}$ 
& 10.88 
& 8.61\,(\SI{-20.9}{\percent})
& 7.91\,(\SI{-27.3}{\percent}) 
& 13.69 
& 9.87\,(\SI{-27.9}{\percent})
& 8.68\,(\SI{-36.6}{\percent}) \\

Thermal system / $\si{\kilo\watt\hour}$ 
& 2.87 
& 1.58\,(\SI{-44.9}{\percent})
& 0.96\,(\SI{-66.6}{\percent}) 
& 19.80 
& 10.81\,(\SI{-45.4}{\percent})
& 7.37\,(\SI{-62.8}{\percent}) \\

Battery losses / $\si{\kilo\watt\hour}$ 
& 1.78 
& 4.54\,(+\SI{155.1}{\percent})
& 3.94\,(+\SI{121.3}{\percent}) 
& 2.41 
& 4.59\,(+\SI{90.5}{\percent})
& 4.06\,(+\SI{68.5}{\percent}) \\

\addlinespace[0.5ex]\bottomrule
\multicolumn{7}{l}{Conv.:\,Conventional.\quad Lit.:\,Literature-derived unidirectional benchmark~\cite{fuModelPredictiveControl2025,varlesePredictiveFuelCell2025}.}
\end{tabular}
\label{tab:elecWork}
\end{table*}

In all these nominal simulations, the imposed \gls{soc} constraints are satisfied. By contrast to the predictive strategies, the conventional strategy violates the upper temperature limit of the \glspl{fc} for \SI{284.9}{\second} at \SI{20}{\celsius} and for \SI{999}{\second} at \SI{40}{\celsius}, with maximum violations of \SI{6.64}{\kelvin} and \SI{8.00}{\kelvin}, respectively. 

\begin{figure}[!ht] 
    \centering
    \begin{subfigure}[b]{1\linewidth}
        \centering
        {%
        \fontsize{10}{11}\selectfont
        \def\svgwidth{1\textwidth}
        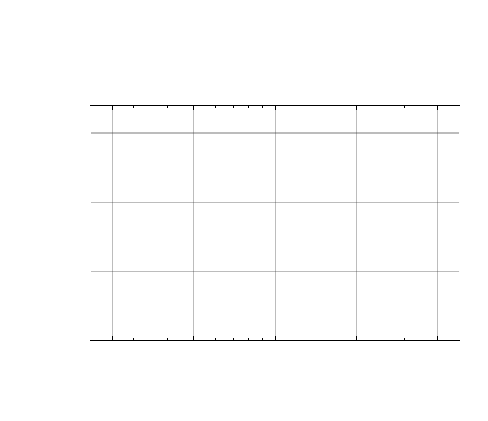%
        }%
        \caption{}
        \label{fig:weightSensitivityEMS}
    \end{subfigure}
    \begin{subfigure}[b]{1\linewidth}
        \centering
        {%
        \fontsize{10}{11}\selectfont
        \def\svgwidth{1\textwidth}
        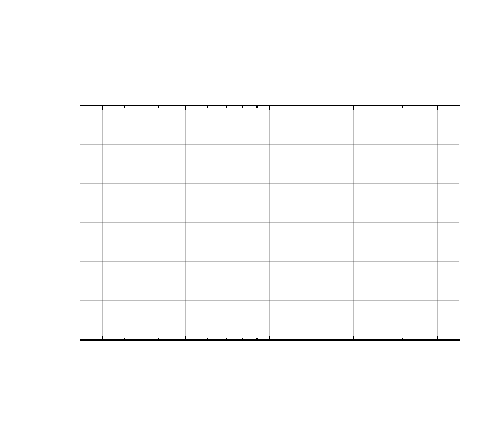%
        }%
        \caption{}
        \label{fig:weightSensitivityTMS}
    \end{subfigure}
    \caption{{Weighting sensitivity of \gls{miptems} for the \gls{lh} (excluding the initial \SI{1000}{\second}) at \SI{40}{\celsius}: \subref{fig:weightSensitivityEMS} trade-off between hydrogen consumption and \gls{soc} tracking, \subref{fig:weightSensitivityTMS} trade-off between thermal auxiliary energy $E_\mathrm{aux}^\mathrm{th}$ and temperature tracking. Values denote changes relative to the nominal parametrization $\rho_i=1$, red crosses indicate cases in which the maximum \gls{fc} temperature exceeds \SI{87}{\celsius}.}} 
    \label{fig:weightSensitivity}
\end{figure}

{The relative changes obtained from the \gls{ems} and \gls{tms}
weighting sweeps are shown in Fig.~\ref{fig:weightSensitivity}. Here, the thermal auxiliary energy $E_\mathrm{aux}^\mathrm{th}$ denotes the electrical energy consumed by the radiator fan and coolant pump over the evaluation interval.} 

{The effect of unavailable route-preview information is summarized in Tab.~\ref{tab:routePreview}. At \SI{40}{\celsius}, the upper \gls{fc} temperature limit is exceeded for \SI{69.6}{\second}, with a maximum violation of \SI{0.7}{\kelvin}.}

\begin{table}[ht!]
\centering
\caption{{Performance of \gls{miptems} without route-preview information for the \gls{lh} (excluding \SI{1000}{\second} warm-up phase) at (a)~\SI{20}{\celsius} and (b)~\SI{40}{\celsius}. Values in parentheses denote the relative change with respect to the \gls{miptems} with a \SI{54}{\second} route-preview horizon.}}
\normalsize
\setlength{\tabcolsep}{6pt}
\begin{tabular}{l c c}
\toprule
& (a)~\SI{20}{\celsius}
& (b)~\SI{40}{\celsius} \\
\midrule\addlinespace[0.5ex]

$m_\mathrm{H\textsubscript{2}}^\mathrm{corr}\,/\,\si{\kilogram}$
& 6.37\,(+\SI{0.2}{\percent})
& 6.73\,(+\SI{0.7}{\percent}) \\

$\mathrm{MAE}\left(\mathrm{SoC}\right)\,/\,\si{\percent}$ 
& 4.94\,(+\SI{1.0}{\percent})
& 5.26\,(+\SI{0.8}{\percent}) \\

$\mathrm{MAE}\left(\Delta T_\mathrm{FC}\right)\,/\,\si{\kelvin}$
& 0.21\,(\SI{-22.2}{\percent})
& 0.37\,(+\SI{8.8}{\percent}) \\

$\mathrm{MAE}\left(T_\mathrm{FC,in}\right)\,/\,\si{\kelvin}$
& 2.29\,(+\SI{19.9}{\percent})
& 1.06\,(+\SI{6.0}{\percent}) \\

$T_\mathrm{FC,max}\,/\,\si{\celsius}$
& 81.6
& 87.7\\

\addlinespace[0.5ex]\bottomrule
\end{tabular}
\label{tab:routePreview}
\end{table}

The maximum execution time of the \gls{miptems} per sampling instant is \SI{22}{\milli\second}, measured on an Intel Core i7-1370P processor running at \SI{1.9}{\giga\hertz}.
\section{Discussion}\label{sec:4_Discussion}

\subsection{MIPTEMS improves thermal tracking and hydrogen consumption}

{In the following, \gls{soc} and \gls{fc} power allocation characterize the \gls{ems}, while $\Delta T_\mathrm{FC}$, $T_\mathrm{FC,in}$, and fan and pump operation characterize the \gls{tms}. The corrected hydrogen consumption reflects their combined effect.}

{The results show that both predictive strategies improve energetic and thermal performance compared with the conventional baseline, while \gls{miptems} provides additional benefits over the literature-derived unidirectional benchmark. Relative to the conventional strategy, \gls{miptems} reduces corrected hydrogen consumption by \SI{4.9}{\percent} at \SI{20}{\celsius} and by \SI{14.4}{\percent} at \SI{40}{\celsius}, while the \gls{mae} of $\Delta T_\mathrm{FC}$ decreases by \SI{80.6}{\percent} and \SI{74.8}{\percent}, respectively. Compared with the predictive benchmark, \gls{miptems} further reduces corrected hydrogen consumption by \SI{2.2}{\percent} and \SI{5.0}{\percent}, and the $\Delta T_\mathrm{FC}$ tracking error by \SI{75.0}{\percent} and \SI{59.0}{\percent}. For $T_\mathrm{FC,in}$, the \gls{mae} is further reduced by \SI{48.0}{\percent} at \SI{20}{\celsius}, whereas both predictive strategies achieve comparable tracking at \SI{40}{\celsius}. Thus, \gls{miptems} improves performance beyond both the conventional strategy and the literature-derived unidirectional predictive benchmark.}

\subsection{Why does hydrogen consumption decrease?}

{The lower hydrogen consumption of the predictive strategies can be attributed to two common mechanisms and an additional coordination effect of \gls{miptems}. 
(1)~Both predictive \gls{ems} formulations optimize the power distribution between the \glspl{fc} and the battery over the prediction horizon, thereby shifting \gls{fc} operation toward favorable operating points and reducing dynamic loading. Compared with the conventional strategy, the resulting electrical work of the \gls{fc} \gls{bop} decreases by \SI{20.9}{\percent} and \SI{27.9}{\percent} for the literature-derived benchmark and by \SI{27.3}{\percent} and \SI{36.6}{\percent} for \gls{miptems} at \SI{20}{\celsius} and \SI{40}{\celsius}, respectively.}

{(2)~Both predictive \gls{tms} formulations anticipate thermal loads and optimize fan and pump operation instead of reacting solely to measured temperatures. Consequently, thermal-system electrical work decreases by \SI{44.9}{\percent} and \SI{45.4}{\percent} for the literature-derived benchmark and by \SI{66.6}{\percent} and \SI{62.8}{\percent} for \gls{miptems} at \SI{20}{\celsius} and \SI{40}{\celsius}, respectively. The reduction is further supported by lower \gls{fc} waste heat due to more efficient \gls{fc} operation.}

{(3)~In contrast to the unidirectional benchmark, \gls{miptems} additionally returns predicted fan and pump power trajectories from the \gls{tms} to the \gls{ems}, allowing future thermal auxiliary demand to be considered in the \gls{fc} power split. Compared with the literature-derived benchmark, the overall \gls{miptems} formulation achieves a further reduction in \gls{fc} \gls{bop} work of \SI{8.1}{\percent} and \SI{12.1}{\percent} and in thermal-system work of \SI{39.2}{\percent} and \SI{31.8}{\percent} at \SI{20}{\celsius} and \SI{40}{\celsius}, respectively. The additional decreases in hydrogen consumption of \SI{2.2}{\percent} and \SI{5.0}{\percent} are associated with bidirectional information exchange and with further differences in the optimization formulation and prediction setup.}

\subsection{Why does the thermal behavior improve?}

{The improved thermal performance of both predictive strategies is primarily enabled by the predictive \gls{ems}-to-\gls{tms} information path. By receiving predicted \gls{fc} power trajectories, the \gls{tms} can anticipate future thermal loads and adjust fan speed and coolant flow before the corresponding temperature response occurs. Accordingly, the literature-derived benchmark already reduces both thermal tracking errors compared with the conventional strategy.}

{In \gls{miptems}, the additional \gls{tms}-to-\gls{ems} information path feeds the predicted thermal auxiliary demand back into the power-split optimization and thereby also influences the future thermal load. In addition, the resulting smoother \gls{fc} power trajectories generated by the \gls{ems} reduce temporal gradients in heat generation, thereby facilitating tracking of the thermal reference trajectories. This coordinated behavior is accompanied by a further reduction in the $\Delta T_\mathrm{FC}$ tracking error at both ambient temperatures. For $T_\mathrm{FC,in}$, the additional improvement is pronounced at \SI{20}{\celsius}, whereas both predictive strategies achieve comparable tracking at \SI{40}{\celsius}.}

{Beyond improved tracking quality, both predictive strategies satisfy the upper \gls{fc} temperature constraint in the nominal simulations, whereas the conventional strategy violates the limit for substantial periods at both ambient temperatures. Since \gls{fc} temperatures above \SI{87}{\celsius} require power derating to protect the system, these violations are not merely a control-quality issue but directly affect operating robustness. Predictive thermal coordination therefore improves the vehicle's ability to sustain admissible \gls{fc} operation under demanding \gls{lh} conditions.}

\subsection{What does the increased SoC deviation indicate?}

{The increased \gls{soc} deviation indicates that \gls{miptems} uses the battery more actively as a dynamic buffer, enabling smoother \gls{fc} power trajectories and more efficient \gls{fc} operation. Compared with the literature-derived benchmark, \gls{miptems} exhibits a higher \gls{soc} \gls{mae} by \SI{68.0}{\percent} at \SI{20}{\celsius} and \SI{39.9}{\percent} at \SI{40}{\celsius}, while battery losses are lower by \SI{13.2}{\percent} and \SI{11.5}{\percent}, respectively. The larger \gls{soc} deviation therefore reflects a different utilization of the available battery energy rather than proportionally higher losses. Relative to the conventional strategy, the increased battery losses remain compensated by the reduced electrical work of the \gls{fc} \gls{bop} and thermal system. By using route information and predicted thermal auxiliary loads, \gls{miptems} can exploit this battery flexibility while respecting the imposed \gls{soc} constraints.}

\subsection{{How does the objective weighting affect performance?}}

{The sensitivity analysis confirms clear trade-offs between the competing objectives. For the \gls{ems}, reducing $\rho_\mathrm{EMS}$ to 0.25 lowers hydrogen consumption by \SI{3.4}{\percent}, but increases the \gls{soc} \gls{mae} by \SI{202.1}{\percent}. Increasing $\rho_\mathrm{EMS}$ improves \gls{soc} tracking at the expense of hydrogen consumption, with $\rho_\mathrm{EMS}=4$ additionally violating the upper \gls{fc} temperature limit. For the \gls{tms}, $\rho_\mathrm{TMS}=0.5$ reduces thermal auxiliary energy by \SI{11.8}{\percent}, but increases the $T_\mathrm{FC,in}$ \gls{mae} by \SI{24.3}{\percent}, whereas $\rho_\mathrm{TMS}=2$ improves temperature tracking at an auxiliary-energy increase of \SI{6.1}{\percent}. The nominal parametrization $\rho_i=1$ therefore provides a balanced compromise between the investigated objectives within the considered range of weights.}

\subsection{Why is the proposed strategy relevant in practice?}

{From a practical control perspective, the proposed \gls{miptems} combines bidirectional predictive coordination with a modular control architecture. The \gls{ems} and \gls{tms} remain separate optimization problems and exchange only predicted trajectories rather than being merged into a monolithic optimization problem. This preserves transparency, maintainability, and calibration flexibility while enabling cross-domain coordination beyond the conventional decoupled strategy and the literature-derived unidirectional benchmark.}

{Practical deployment also requires operation when route-preview information is temporarily unavailable. The analysis without route preview shows that the energetic performance of \gls{miptems} is largely preserved, with an increase in corrected hydrogen consumption below \SI{1}{\percent} at both investigated ambient temperatures. However, at \SI{40}{\celsius}, the upper \gls{fc} temperature limit is slightly exceeded, indicating that route preview remains particularly relevant under thermally demanding operating conditions.}

{\Gls{miptems} requires a maximum execution time of \SI{22}{\milli\second} per sampling instant on an Intel Core i7-1370P processor running at \SI{1.9}{\giga\hertz}, corresponding to \SI{11}{\percent} of the available \SI{200}{\milli\second} sampling interval. Since the \gls{ems} and \gls{tms} solve separate \glspl{nlp}, their execution can be distributed across multiple processor cores, subject to the scheduling of the trajectory exchange. This provides additional potential to reduce the combined wall-clock time, thereby increasing the timing margin for embedded implementation. For reference, high-performance automotive processors such as the NXP S32N7 provide up to eight Arm Cortex-A78AE cores operating at up to \SI{1.8}{\giga\hertz}~\cite{nxp_semiconductors_s32n7_2024}. Although execution times cannot be inferred from clock frequency across different processor architectures, the code-generation-compatible implementation, measured timing margin, and potential for multi-core execution provide a basis for transfer to automotive computing platforms. Worst-case execution time, scheduling behavior, and memory demand nevertheless require validation on the target control unit.}

\subsection{Limitations and outlook}
The present study has limitations: (1)~The analysis relies on simulation results for a single vehicle architecture and a single route profile. {Consequently, the quantitative benefits observed in this study cannot yet be assumed to transfer directly to a real vehicle.} (2)~{The analysis without route preview addresses unavailable route information, while robustness against erroneous predictions remains to be investigated.} (3)~The study focuses on hydrogen consumption and thermal tracking, while the long-term aging effects of the \glspl{fc} and the battery are not yet explicitly included in the optimization. (4) The evaluation excludes the first \SI{1000}{\second} of the cycle in order to isolate thermally established \gls{lh} operation. Consequently, start-up and warm-up control performance are not assessed here.

Future work should therefore address several extensions. 
A first step is to extend the formulation toward degradation-aware control, including lifetime-related objectives that explicitly focus on nominal vehicle operation. A second step is to validate the concept experimentally on a representative test stand or vehicle platform. Such investigations will show the extent to which the observed simulation benefits can be transferred to practical heavy-duty \gls{fc} applications.
\section{Conclusion}\label{sec:5_Conclusion} 

This contribution shows that coordinated predictive energy and thermal management can improve the operation of \gls{fc} electric trucks. By coupling predictive \gls{ems} and \gls{tms}, \gls{miptems} shifts the \gls{fc} systems toward efficient operating regions, reduces thermal auxiliary demand, and improves thermal tracking, thereby lowering hydrogen consumption, especially at high ambient temperature. Compared with the literature-derived unidirectional predictive benchmark, \gls{miptems} further reduces hydrogen consumption by up to \SI{5.0}{\percent} while preserving the modular structure of the two supervisory strategies. The measured computation times indicate potential for embedded implementation, although validation on target hardware remains necessary.
\section*{Acknowledgment}\label{sec:Acknowledgment}
This work was supported by the Federal Ministry for Economic Affairs and Energy under the grant number 03EN5037C. The authors are responsible for the content of this publication.
 
\section*{Declaration of Generative AI and AI-assisted Technologies in the Writing Process}\label{sec:AI}
During the preparation of this work, the authors used ChatGPT (OpenAI, GPT-5.6 Sol) to improve the readability and language of the manuscript. After using this tool, the authors reviewed and edited the content as needed and take full responsibility and accountability for the content of the publication.

\bibliographystyle{IEEEtran}
\bibliography{references}

\end{document}

%% file: figures/Abb_4.pdf_tex
\begingroup%
  \makeatletter%
  \providecommand\color[2][]{%
    \errmessage{(Inkscape) Color is used for the text in Inkscape, but the package 'color.sty' is not loaded}%
    \renewcommand\color[2][]{}%
  }%
  \providecommand\transparent[1]{%
    \errmessage{(Inkscape) Transparency is used (non-zero) for the text in Inkscape, but the package 'transparent.sty' is not loaded}%
    \renewcommand\transparent[1]{}%
  }%
  \providecommand\rotatebox[2]{#2}%
  \newcommand*\fsize{\dimexpr\f@size pt\relax}%
  \newcommand*\lineheight[1]{\fontsize{\fsize}{#1\fsize}\selectfont}%
  \ifx\svgwidth\undefined%
    \setlength{\unitlength}{178.92396702bp}%
    \ifx\svgscale\undefined%
      \relax%
    \else%
      \setlength{\unitlength}{\unitlength * \real{\svgscale}}%
    \fi%
  \else%
    \setlength{\unitlength}{\svgwidth}%
  \fi%
  \global\let\svgwidth\undefined%
  \global\let\svgscale\undefined%
  \makeatother%
  \begin{picture}(1,0.51788388)%
    \lineheight{1}%
    \setlength\tabcolsep{0pt}%
    \put(0,0){\includegraphics[width=\unitlength,page=1]{Abb_4.pdf}}%
    \put(0.56135583,0.37393169){\color[rgb]{0.16862745,0.16470588,0.16078431}\makebox(0,0)[t]{\lineheight{1.25}\smash{\begin{tabular}[t]{c}EMS\end{tabular}}}}%
    \put(0.56529857,0.07231132){\color[rgb]{0.16862745,0.16470588,0.16078431}\makebox(0,0)[t]{\lineheight{1.25}\smash{\begin{tabular}[t]{c}TMS\end{tabular}}}}%
    \put(0.04301321,0.42186681){\color[rgb]{0.16862745,0.16470588,0.16078431}\makebox(0,0)[t]{\lineheight{1.25}\smash{\begin{tabular}[t]{c}$\V{y}_\mathrm{m}$\end{tabular}}}}%
    \put(0.82819815,0.43417541){\color[rgb]{0.16862745,0.16470588,0.16078431}\makebox(0,0)[lt]{\lineheight{1.25}\smash{\begin{tabular}[t]{l}$\V{u}_\mathrm{EMS}^*$\end{tabular}}}}%
    \put(0.82986163,0.03691239){\color[rgb]{0.16862745,0.16470588,0.16078431}\makebox(0,0)[lt]{\lineheight{1.25}\smash{\begin{tabular}[t]{l}$\V{u}_\mathrm{TMS}^*$\end{tabular}}}}%
    \put(0.39402895,0.22715413){\color[rgb]{0.16862745,0.16470588,0.16078431}\makebox(0,0)[rt]{\lineheight{1.25}\smash{\begin{tabular}[t]{r}$\V{P}_\mathrm{fan}^\mathrm{pred}, \V{P}_\mathrm{pump}^\mathrm{pred}$\end{tabular}}}}%
    \put(0.72072993,0.22715413){\color[rgb]{0.16862745,0.16470588,0.16078431}\makebox(0,0)[rt]{\lineheight{1.25}\smash{\begin{tabular}[t]{r}$\V{P}_\mathrm{FC1}^\mathrm{pred}, \V{P}_\mathrm{FC2}^\mathrm{pred}$\end{tabular}}}}%
    \put(0,0){\includegraphics[width=\unitlength,page=2]{Abb_4.pdf}}%
  \end{picture}%
\endgroup%

%% file: figures/Abb_5a.pdf_tex
\begingroup%
  \makeatletter%
  \providecommand\color[2][]{%
    \errmessage{(Inkscape) Color is used for the text in Inkscape, but the package 'color.sty' is not loaded}%
    \renewcommand\color[2][]{}%
  }%
  \providecommand\transparent[1]{%
    \errmessage{(Inkscape) Transparency is used (non-zero) for the text in Inkscape, but the package 'transparent.sty' is not loaded}%
    \renewcommand\transparent[1]{}%
  }%
  \providecommand\rotatebox[2]{#2}%
  \newcommand*\fsize{\dimexpr\f@size pt\relax}%
  \newcommand*\lineheight[1]{\fontsize{\fsize}{#1\fsize}\selectfont}%
  \ifx\svgwidth\undefined%
    \setlength{\unitlength}{203.82774533bp}%
    \ifx\svgscale\undefined%
      \relax%
    \else%
      \setlength{\unitlength}{\unitlength * \real{\svgscale}}%
    \fi%
  \else%
    \setlength{\unitlength}{\svgwidth}%
  \fi%
  \global\let\svgwidth\undefined%
  \global\let\svgscale\undefined%
  \makeatother%
  \begin{picture}(1,0.48489663)%
    \lineheight{1}%
    \setlength\tabcolsep{0pt}%
    \put(0,0){\includegraphics[width=\unitlength,page=1]{Abb_5a.pdf}}%
    \put(0.7171892,0.41908483){\color[rgb]{0.16862745,0.16470588,0.16078431}\makebox(0,0)[t]{\lineheight{1.25}\smash{\begin{tabular}[t]{c}Plant\end{tabular}}}}%
    \put(0.71836303,0.10225446){\color[rgb]{0.16862745,0.16470588,0.16078431}\makebox(0,0)[t]{\lineheight{1.25}\smash{\begin{tabular}[t]{c}MIPTEMS\end{tabular}}}}%
    \put(0,0){\includegraphics[width=\unitlength,page=2]{Abb_5a.pdf}}%
    \put(0.1711208,0.41908483){\color[rgb]{0.16862745,0.16470588,0.16078431}\makebox(0,0)[t]{\lineheight{1.25}\smash{\begin{tabular}[t]{c}Route\end{tabular}}}}%
    \put(0,0){\includegraphics[width=\unitlength,page=3]{Abb_5a.pdf}}%
    \put(0.41367892,0.42234281){\color[rgb]{0.16862745,0.16470588,0.16078431}\makebox(0,0)[t]{\lineheight{1.25}\smash{\begin{tabular}[t]{c}$\V{r}$\end{tabular}}}}%
    \put(0.4895789,0.14611414){\color[rgb]{0.16862745,0.16470588,0.16078431}\makebox(0,0)[t]{\lineheight{1.25}\smash{\begin{tabular}[t]{c}$\V{u}$\end{tabular}}}}%
    \put(0.94218508,0.14611414){\color[rgb]{0.16862745,0.16470588,0.16078431}\makebox(0,0)[t]{\lineheight{1.25}\smash{\begin{tabular}[t]{c}$\V{y}_\mathrm{m}$\end{tabular}}}}%
  \end{picture}%
\endgroup%

%% file: figures/Abb_5b.pdf_tex
\begingroup%
  \makeatletter%
  \providecommand\color[2][]{%
    \errmessage{(Inkscape) Color is used for the text in Inkscape, but the package 'color.sty' is not loaded}%
    \renewcommand\color[2][]{}%
  }%
  \providecommand\transparent[1]{%
    \errmessage{(Inkscape) Transparency is used (non-zero) for the text in Inkscape, but the package 'transparent.sty' is not loaded}%
    \renewcommand\transparent[1]{}%
  }%
  \providecommand\rotatebox[2]{#2}%
  \newcommand*\fsize{\dimexpr\f@size pt\relax}%
  \newcommand*\lineheight[1]{\fontsize{\fsize}{#1\fsize}\selectfont}%
  \ifx\svgwidth\undefined%
    \setlength{\unitlength}{255.99995771bp}%
    \ifx\svgscale\undefined%
      \relax%
    \else%
      \setlength{\unitlength}{\unitlength * \real{\svgscale}}%
    \fi%
  \else%
    \setlength{\unitlength}{\svgwidth}%
  \fi%
  \global\let\svgwidth\undefined%
  \global\let\svgscale\undefined%
  \makeatother%
  \begin{picture}(1,0.55468708)%
    \lineheight{1}%
    \setlength\tabcolsep{0pt}%
    \put(0,0){\includegraphics[width=\unitlength,page=1]{Abb_5b.pdf}}%
    \put(0.48802074,0.02539059){\color[rgb]{0.12941176,0.12941176,0.12941176}\makebox(0,0)[t]{\lineheight{1.25}\smash{\begin{tabular}[t]{c}Position / km\end{tabular}}}}%
    \put(0,0){\includegraphics[width=\unitlength,page=2]{Abb_5b.pdf}}%
    \put(0.15683835,0.0761718){\color[rgb]{0.12941176,0.12941176,0.12941176}\makebox(0,0)[t]{\lineheight{1.25}\smash{\begin{tabular}[t]{c}0\end{tabular}}}}%
    \put(0.29126003,0.0761718){\color[rgb]{0.12941176,0.12941176,0.12941176}\makebox(0,0)[t]{\lineheight{1.25}\smash{\begin{tabular}[t]{c}20\end{tabular}}}}%
    \put(0.42493272,0.0761718){\color[rgb]{0.12941176,0.12941176,0.12941176}\makebox(0,0)[t]{\lineheight{1.25}\smash{\begin{tabular}[t]{c}40\end{tabular}}}}%
    \put(0.557794,0.0761718){\color[rgb]{0.12941176,0.12941176,0.12941176}\makebox(0,0)[t]{\lineheight{1.25}\smash{\begin{tabular}[t]{c}60\end{tabular}}}}%
    \put(0.69108053,0.0761718){\color[rgb]{0.12941176,0.12941176,0.12941176}\makebox(0,0)[t]{\lineheight{1.25}\smash{\begin{tabular}[t]{c}80\end{tabular}}}}%
    \put(0.82370149,0.0761718){\color[rgb]{0.12941176,0.12941176,0.12941176}\makebox(0,0)[t]{\lineheight{1.25}\smash{\begin{tabular}[t]{c}100\end{tabular}}}}%
    \put(0.05468743,0.29786038){\color[rgb]{0,0,0}\rotatebox{90}{\makebox(0,0)[t]{\lineheight{1.25}\smash{\begin{tabular}[t]{c}Target speed / km/h\end{tabular}}}}}%
    \put(0,0){\includegraphics[width=\unitlength,page=3]{Abb_5b.pdf}}%
    \put(0.1403045,0.11376943){\color[rgb]{0,0,0}\makebox(0,0)[rt]{\lineheight{1.25}\smash{\begin{tabular}[t]{r}0\end{tabular}}}}%
    \put(0.14199824,0.18466782){\color[rgb]{0,0,0}\makebox(0,0)[rt]{\lineheight{1.25}\smash{\begin{tabular}[t]{r}20\end{tabular}}}}%
    \put(0.14264674,0.2555662){\color[rgb]{0,0,0}\makebox(0,0)[rt]{\lineheight{1.25}\smash{\begin{tabular}[t]{r}40\end{tabular}}}}%
    \put(0.14067118,0.32646459){\color[rgb]{0,0,0}\makebox(0,0)[rt]{\lineheight{1.25}\smash{\begin{tabular}[t]{r}60\end{tabular}}}}%
    \put(0.1405596,0.39736298){\color[rgb]{0,0,0}\makebox(0,0)[rt]{\lineheight{1.25}\smash{\begin{tabular}[t]{r}80\end{tabular}}}}%
    \put(0.13862984,0.46826136){\color[rgb]{0,0,0}\makebox(0,0)[rt]{\lineheight{1.25}\smash{\begin{tabular}[t]{r}100\end{tabular}}}}%
    \put(0,0){\includegraphics[width=\unitlength,page=4]{Abb_5b.pdf}}%
    \put(0.97070307,0.28890597){\color[rgb]{0.39215686,0.39607843,0.40392157}\rotatebox{90}{\makebox(0,0)[t]{\lineheight{1.25}\smash{\begin{tabular}[t]{c}Relative elevation / m\end{tabular}}}}}%
    \put(0,0){\includegraphics[width=\unitlength,page=5]{Abb_5b.pdf}}%
    \put(0.84179682,0.11376943){\color[rgb]{0.39215686,0.39607843,0.40392157}\makebox(0,0)[lt]{\lineheight{1.25}\smash{\begin{tabular}[t]{l}-100\end{tabular}}}}%
    \put(0.84179682,0.18466782){\color[rgb]{0.39215686,0.39607843,0.40392157}\makebox(0,0)[lt]{\lineheight{1.25}\smash{\begin{tabular}[t]{l}-50\end{tabular}}}}%
    \put(0.84179682,0.2555662){\color[rgb]{0.39215686,0.39607843,0.40392157}\makebox(0,0)[lt]{\lineheight{1.25}\smash{\begin{tabular}[t]{l}0\end{tabular}}}}%
    \put(0.84179682,0.32646459){\color[rgb]{0.39215686,0.39607843,0.40392157}\makebox(0,0)[lt]{\lineheight{1.25}\smash{\begin{tabular}[t]{l}50\end{tabular}}}}%
    \put(0.84179682,0.39736298){\color[rgb]{0.39215686,0.39607843,0.40392157}\makebox(0,0)[lt]{\lineheight{1.25}\smash{\begin{tabular}[t]{l}100\end{tabular}}}}%
    \put(0.84179682,0.46826136){\color[rgb]{0.39215686,0.39607843,0.40392157}\makebox(0,0)[lt]{\lineheight{1.25}\smash{\begin{tabular}[t]{l}150\end{tabular}}}}%
  \end{picture}%
\endgroup%

%% file: figures/Abb_6.pdf_tex
\begingroup%
  \makeatletter%
  \providecommand\color[2][]{%
    \errmessage{(Inkscape) Color is used for the text in Inkscape, but the package 'color.sty' is not loaded}%
    \renewcommand\color[2][]{}%
  }%
  \providecommand\transparent[1]{%
    \errmessage{(Inkscape) Transparency is used (non-zero) for the text in Inkscape, but the package 'transparent.sty' is not loaded}%
    \renewcommand\transparent[1]{}%
  }%
  \providecommand\rotatebox[2]{#2}%
  \newcommand*\fsize{\dimexpr\f@size pt\relax}%
  \newcommand*\lineheight[1]{\fontsize{\fsize}{#1\fsize}\selectfont}%
  \ifx\svgwidth\undefined%
    \setlength{\unitlength}{483.00094004bp}%
    \ifx\svgscale\undefined%
      \relax%
    \else%
      \setlength{\unitlength}{\unitlength * \real{\svgscale}}%
    \fi%
  \else%
    \setlength{\unitlength}{\svgwidth}%
  \fi%
  \global\let\svgwidth\undefined%
  \global\let\svgscale\undefined%
  \makeatother%
  \begin{picture}(1,0.46997867)%
    \lineheight{1}%
    \setlength\tabcolsep{0pt}%
    \put(0,0){\includegraphics[width=\unitlength,page=1]{Abb_6.pdf}}%
    \put(0.19540505,0.3985502){\color[rgb]{0.12941176,0.12941176,0.12941176}\makebox(0,0)[t]{\lineheight{1.25}\smash{\begin{tabular}[t]{c}\textbf{EMS}\end{tabular}}}}%
    \put(0,0){\includegraphics[width=\unitlength,page=2]{Abb_6.pdf}}%
    \put(0.19389472,0.0139752){\color[rgb]{0.12941176,0.12941176,0.12941176}\makebox(0,0)[t]{\lineheight{1.25}\smash{\begin{tabular}[t]{c}$t$ / s\end{tabular}}}}%
    \put(0,0){\includegraphics[width=\unitlength,page=3]{Abb_6.pdf}}%
    \put(0.08351905,0.04089027){\color[rgb]{0.12941176,0.12941176,0.12941176}\makebox(0,0)[t]{\lineheight{1.25}\smash{\begin{tabular}[t]{c}1000\end{tabular}}}}%
    \put(0.19532013,0.04089027){\color[rgb]{0.12941176,0.12941176,0.12941176}\makebox(0,0)[t]{\lineheight{1.25}\smash{\begin{tabular}[t]{c}1500\end{tabular}}}}%
    \put(0.30738938,0.04089027){\color[rgb]{0.12941176,0.12941176,0.12941176}\makebox(0,0)[t]{\lineheight{1.25}\smash{\begin{tabular}[t]{c}2000\end{tabular}}}}%
    \put(0.02898632,0.12093542){\color[rgb]{0.12941176,0.12941176,0.12941176}\rotatebox{90}{\makebox(0,0)[t]{\lineheight{1.25}\smash{\begin{tabular}[t]{c}$P_\mathrm{FC}$ / kW\end{tabular}}}}}%
    \put(0,0){\includegraphics[width=\unitlength,page=4]{Abb_6.pdf}}%
    \put(0.07526277,0.0697101){\color[rgb]{0.12941176,0.12941176,0.12941176}\makebox(0,0)[rt]{\lineheight{1.25}\smash{\begin{tabular}[t]{r}20\end{tabular}}}}%
    \put(0.07501003,0.09342642){\color[rgb]{0.12941176,0.12941176,0.12941176}\makebox(0,0)[rt]{\lineheight{1.25}\smash{\begin{tabular}[t]{r}50\end{tabular}}}}%
    \put(0.07503025,0.11714275){\color[rgb]{0.12941176,0.12941176,0.12941176}\makebox(0,0)[rt]{\lineheight{1.25}\smash{\begin{tabular}[t]{r}80\end{tabular}}}}%
    \put(0.07427609,0.140857){\color[rgb]{0.12941176,0.12941176,0.12941176}\makebox(0,0)[rt]{\lineheight{1.25}\smash{\begin{tabular}[t]{r}110\end{tabular}}}}%
    \put(0.07425992,0.16457332){\color[rgb]{0.12941176,0.12941176,0.12941176}\makebox(0,0)[rt]{\lineheight{1.25}\smash{\begin{tabular}[t]{r}140\end{tabular}}}}%
    \put(0,0){\includegraphics[width=\unitlength,page=5]{Abb_6.pdf}}%
    \put(0.19466202,0.18581759){\color[rgb]{0.12941176,0.12941176,0.12941176}\makebox(0,0)[t]{\lineheight{1.25}\smash{\begin{tabular}[t]{c}FC Stack Power\end{tabular}}}}%
    \put(0,0){\includegraphics[width=\unitlength,page=6]{Abb_6.pdf}}%
    \put(0.15838571,0.08033781){\color[rgb]{0.12941176,0.12941176,0.12941176}\makebox(0,0)[lt]{\lineheight{1.25}\smash{\begin{tabular}[t]{l}FC1\end{tabular}}}}%
    \put(0.26397563,0.08033781){\color[rgb]{0.12941176,0.12941176,0.12941176}\makebox(0,0)[lt]{\lineheight{1.25}\smash{\begin{tabular}[t]{l}FC2\end{tabular}}}}%
    \put(0,0){\includegraphics[width=\unitlength,page=7]{Abb_6.pdf}}%
    \put(0.08351905,0.22101423){\color[rgb]{0.12941176,0.12941176,0.12941176}\makebox(0,0)[t]{\lineheight{1.25}\smash{\begin{tabular}[t]{c}1000\end{tabular}}}}%
    \put(0.19478498,0.22101423){\color[rgb]{0.12941176,0.12941176,0.12941176}\makebox(0,0)[t]{\lineheight{1.25}\smash{\begin{tabular}[t]{c}1500\end{tabular}}}}%
    \put(0.30794513,0.22101423){\color[rgb]{0.12941176,0.12941176,0.12941176}\makebox(0,0)[t]{\lineheight{1.25}\smash{\begin{tabular}[t]{c}2000\end{tabular}}}}%
    \put(0.03519749,0.3011117){\color[rgb]{0.12941176,0.12941176,0.12941176}\rotatebox{90}{\makebox(0,0)[t]{\lineheight{1.25}\smash{\begin{tabular}[t]{c}$\mathrm{SoC}$ / -\end{tabular}}}}}%
    \put(0,0){\includegraphics[width=\unitlength,page=8]{Abb_6.pdf}}%
    \put(0.07460161,0.25452764){\color[rgb]{0.12941176,0.12941176,0.12941176}\makebox(0,0)[rt]{\lineheight{1.25}\smash{\begin{tabular}[t]{r}0.3\end{tabular}}}}%
    \put(0.07471282,0.28170255){\color[rgb]{0.12941176,0.12941176,0.12941176}\makebox(0,0)[rt]{\lineheight{1.25}\smash{\begin{tabular}[t]{r}0.5\end{tabular}}}}%
    \put(0.07460161,0.30887642){\color[rgb]{0.12941176,0.12941176,0.12941176}\makebox(0,0)[rt]{\lineheight{1.25}\smash{\begin{tabular}[t]{r}0.7\end{tabular}}}}%
    \put(0.07463194,0.33605029){\color[rgb]{0.12941176,0.12941176,0.12941176}\makebox(0,0)[rt]{\lineheight{1.25}\smash{\begin{tabular}[t]{r}0.9\end{tabular}}}}%
    \put(0,0){\includegraphics[width=\unitlength,page=9]{Abb_6.pdf}}%
    \put(0.19530396,0.36606286){\color[rgb]{0.12941176,0.12941176,0.12941176}\makebox(0,0)[t]{\lineheight{1.25}\smash{\begin{tabular}[t]{c}Battery SoC\end{tabular}}}}%
    \put(0,0){\includegraphics[width=\unitlength,page=10]{Abb_6.pdf}}%
    \put(0.67341959,0.3985502){\color[rgb]{0.12941176,0.12941176,0.12941176}\makebox(0,0)[t]{\lineheight{1.25}\smash{\begin{tabular}[t]{c}\textbf{TMS}\end{tabular}}}}%
    \put(0,0){\includegraphics[width=\unitlength,page=11]{Abb_6.pdf}}%
    \put(0.5130222,0.0139752){\color[rgb]{0.12941176,0.12941176,0.12941176}\makebox(0,0)[t]{\lineheight{1.25}\smash{\begin{tabular}[t]{c}$t$ / s\end{tabular}}}}%
    \put(0,0){\includegraphics[width=\unitlength,page=12]{Abb_6.pdf}}%
    \put(0.40184157,0.04089027){\color[rgb]{0.12941176,0.12941176,0.12941176}\makebox(0,0)[t]{\lineheight{1.25}\smash{\begin{tabular}[t]{c}1000\end{tabular}}}}%
    \put(0.51364265,0.04089027){\color[rgb]{0.12941176,0.12941176,0.12941176}\makebox(0,0)[t]{\lineheight{1.25}\smash{\begin{tabular}[t]{c}1500\end{tabular}}}}%
    \put(0.62571189,0.04089027){\color[rgb]{0.12941176,0.12941176,0.12941176}\makebox(0,0)[t]{\lineheight{1.25}\smash{\begin{tabular}[t]{c}2000\end{tabular}}}}%
    \put(0.37060073,0.1224968){\color[rgb]{0.12941176,0.12941176,0.12941176}\rotatebox{90}{\makebox(0,0)[t]{\lineheight{1.25}\smash{\begin{tabular}[t]{c}$n_\mathrm{fan}$ / 1000/min\end{tabular}}}}}%
    \put(0,0){\includegraphics[width=\unitlength,page=13]{Abb_6.pdf}}%
    \put(0.39249272,0.06081778){\color[rgb]{0.12941176,0.12941176,0.12941176}\makebox(0,0)[rt]{\lineheight{1.25}\smash{\begin{tabular}[t]{r}0\end{tabular}}}}%
    \put(0.39530311,0.09704961){\color[rgb]{0.12941176,0.12941176,0.12941176}\makebox(0,0)[rt]{\lineheight{1.25}\smash{\begin{tabular}[t]{r}1\end{tabular}}}}%
    \put(0.39259382,0.13328144){\color[rgb]{0.12941176,0.12941176,0.12941176}\makebox(0,0)[rt]{\lineheight{1.25}\smash{\begin{tabular}[t]{r}2\end{tabular}}}}%
    \put(0.3924854,0.16951327){\color[rgb]{0.12941176,0.12941176,0.12941176}\makebox(0,0)[rt]{\lineheight{1.25}\smash{\begin{tabular}[t]{r}3\end{tabular}}}}%
    \put(0,0){\includegraphics[width=\unitlength,page=14]{Abb_6.pdf}}%
    \put(0.51387417,0.18581759){\color[rgb]{0.12941176,0.12941176,0.12941176}\makebox(0,0)[t]{\lineheight{1.25}\smash{\begin{tabular}[t]{c}Fan Speed\end{tabular}}}}%
    \put(0,0){\includegraphics[width=\unitlength,page=15]{Abb_6.pdf}}%
    \put(0.82976336,0.0139752){\color[rgb]{0.12941176,0.12941176,0.12941176}\makebox(0,0)[t]{\lineheight{1.25}\smash{\begin{tabular}[t]{c}$t$ / s\end{tabular}}}}%
    \put(0,0){\includegraphics[width=\unitlength,page=16]{Abb_6.pdf}}%
    \put(0.71807614,0.04089027){\color[rgb]{0.12941176,0.12941176,0.12941176}\makebox(0,0)[t]{\lineheight{1.25}\smash{\begin{tabular}[t]{c}1000\end{tabular}}}}%
    \put(0.83118877,0.04089027){\color[rgb]{0.12941176,0.12941176,0.12941176}\makebox(0,0)[t]{\lineheight{1.25}\smash{\begin{tabular}[t]{c}1500\end{tabular}}}}%
    \put(0.94403441,0.04089027){\color[rgb]{0.12941176,0.12941176,0.12941176}\makebox(0,0)[t]{\lineheight{1.25}\smash{\begin{tabular}[t]{c}2000\end{tabular}}}}%
    \put(0.6765009,0.11881625){\color[rgb]{0.12941176,0.12941176,0.12941176}\rotatebox{90}{\makebox(0,0)[t]{\lineheight{1.25}\smash{\begin{tabular}[t]{c}$\dot{m}_\mathrm{pump}$ / kg/s\end{tabular}}}}}%
    \put(0,0){\includegraphics[width=\unitlength,page=17]{Abb_6.pdf}}%
    \put(0.7092157,0.06575773){\color[rgb]{0.12941176,0.12941176,0.12941176}\makebox(0,0)[rt]{\lineheight{1.25}\smash{\begin{tabular}[t]{r}0\end{tabular}}}}%
    \put(0.70936355,0.08552167){\color[rgb]{0.12941176,0.12941176,0.12941176}\makebox(0,0)[rt]{\lineheight{1.25}\smash{\begin{tabular}[t]{r}2\end{tabular}}}}%
    \put(0.70978738,0.10528355){\color[rgb]{0.12941176,0.12941176,0.12941176}\makebox(0,0)[rt]{\lineheight{1.25}\smash{\begin{tabular}[t]{r}4\end{tabular}}}}%
    \put(0.70957862,0.1250475){\color[rgb]{0.12941176,0.12941176,0.12941176}\makebox(0,0)[rt]{\lineheight{1.25}\smash{\begin{tabular}[t]{r}6\end{tabular}}}}%
    \put(0.70931426,0.14480937){\color[rgb]{0.12941176,0.12941176,0.12941176}\makebox(0,0)[rt]{\lineheight{1.25}\smash{\begin{tabular}[t]{r}8\end{tabular}}}}%
    \put(0.7082126,0.16457332){\color[rgb]{0.12941176,0.12941176,0.12941176}\makebox(0,0)[rt]{\lineheight{1.25}\smash{\begin{tabular}[t]{r}10\end{tabular}}}}%
    \put(0,0){\includegraphics[width=\unitlength,page=18]{Abb_6.pdf}}%
    \put(0.83108669,0.18581759){\color[rgb]{0.12941176,0.12941176,0.12941176}\makebox(0,0)[t]{\lineheight{1.25}\smash{\begin{tabular}[t]{c}Coolant Mass Flow\end{tabular}}}}%
    \put(0,0){\includegraphics[width=\unitlength,page=19]{Abb_6.pdf}}%
    \put(0.40184157,0.22101423){\color[rgb]{0.12941176,0.12941176,0.12941176}\makebox(0,0)[t]{\lineheight{1.25}\smash{\begin{tabular}[t]{c}1000\end{tabular}}}}%
    \put(0.51364265,0.22101423){\color[rgb]{0.12941176,0.12941176,0.12941176}\makebox(0,0)[t]{\lineheight{1.25}\smash{\begin{tabular}[t]{c}1500\end{tabular}}}}%
    \put(0.62626764,0.22101423){\color[rgb]{0.12941176,0.12941176,0.12941176}\makebox(0,0)[t]{\lineheight{1.25}\smash{\begin{tabular}[t]{c}2000\end{tabular}}}}%
    \put(0.35973118,0.30192828){\color[rgb]{0.12941176,0.12941176,0.12941176}\rotatebox{90}{\makebox(0,0)[t]{\lineheight{1.25}\smash{\begin{tabular}[t]{c}$\Delta T_\mathrm{FC}$ / K\end{tabular}}}}}%
    \put(0.39268758,0.24094174){\color[rgb]{0.12941176,0.12941176,0.12941176}\makebox(0,0)[rt]{\lineheight{1.25}\smash{\begin{tabular}[t]{r}0\end{tabular}}}}%
    \put(0.39284933,0.26811561){\color[rgb]{0.12941176,0.12941176,0.12941176}\makebox(0,0)[rt]{\lineheight{1.25}\smash{\begin{tabular}[t]{r}5\end{tabular}}}}%
    \put(0.39193747,0.29528948){\color[rgb]{0.12941176,0.12941176,0.12941176}\makebox(0,0)[rt]{\lineheight{1.25}\smash{\begin{tabular}[t]{r}10\end{tabular}}}}%
    \put(0.39209922,0.32246336){\color[rgb]{0.12941176,0.12941176,0.12941176}\makebox(0,0)[rt]{\lineheight{1.25}\smash{\begin{tabular}[t]{r}15\end{tabular}}}}%
    \put(0.39358529,0.34963723){\color[rgb]{0.12941176,0.12941176,0.12941176}\makebox(0,0)[rt]{\lineheight{1.25}\smash{\begin{tabular}[t]{r}20\end{tabular}}}}%
    \put(0,0){\includegraphics[width=\unitlength,page=20]{Abb_6.pdf}}%
    \put(0.51387418,0.36594155){\color[rgb]{0.12941176,0.12941176,0.12941176}\makebox(0,0)[t]{\lineheight{1.25}\smash{\begin{tabular}[t]{c}FC Temperature Spread\end{tabular}}}}%
    \put(0,0){\includegraphics[width=\unitlength,page=21]{Abb_6.pdf}}%
    \put(0.71807614,0.22101423){\color[rgb]{0.12941176,0.12941176,0.12941176}\makebox(0,0)[t]{\lineheight{1.25}\smash{\begin{tabular}[t]{c}1000\end{tabular}}}}%
    \put(0.83118877,0.22101423){\color[rgb]{0.12941176,0.12941176,0.12941176}\makebox(0,0)[t]{\lineheight{1.25}\smash{\begin{tabular}[t]{c}1500\end{tabular}}}}%
    \put(0.94459016,0.22101423){\color[rgb]{0.12941176,0.12941176,0.12941176}\makebox(0,0)[t]{\lineheight{1.25}\smash{\begin{tabular}[t]{c}2000\end{tabular}}}}%
    \put(0.6765009,0.30016698){\color[rgb]{0.12941176,0.12941176,0.12941176}\rotatebox{90}{\makebox(0,0)[t]{\lineheight{1.25}\smash{\begin{tabular}[t]{c}$T_\mathrm{FC,in}$ / °C\end{tabular}}}}}%
    \put(0,0){\includegraphics[width=\unitlength,page=22]{Abb_6.pdf}}%
    \put(0.71010228,0.24094174){\color[rgb]{0.12941176,0.12941176,0.12941176}\makebox(0,0)[rt]{\lineheight{1.25}\smash{\begin{tabular}[t]{r}50\end{tabular}}}}%
    \put(0.71018315,0.27717357){\color[rgb]{0.12941176,0.12941176,0.12941176}\makebox(0,0)[rt]{\lineheight{1.25}\smash{\begin{tabular}[t]{r}60\end{tabular}}}}%
    \put(0.70998096,0.3134054){\color[rgb]{0.12941176,0.12941176,0.12941176}\makebox(0,0)[rt]{\lineheight{1.25}\smash{\begin{tabular}[t]{r}70\end{tabular}}}}%
    \put(0.7101225,0.34963723){\color[rgb]{0.12941176,0.12941176,0.12941176}\makebox(0,0)[rt]{\lineheight{1.25}\smash{\begin{tabular}[t]{r}80\end{tabular}}}}%
    \put(0,0){\includegraphics[width=\unitlength,page=23]{Abb_6.pdf}}%
    \put(0.83110184,0.36594155){\color[rgb]{0.12941176,0.12941176,0.12941176}\makebox(0,0)[t]{\lineheight{1.25}\smash{\begin{tabular}[t]{c}FC Inlet Temperature\end{tabular}}}}%
    \put(0,0){\includegraphics[width=\unitlength,page=24]{Abb_6.pdf}}%
    \put(0.21751023,0.44047561){\color[rgb]{0.12941176,0.12941176,0.12941176}\makebox(0,0)[lt]{\lineheight{1.25}\smash{\begin{tabular}[t]{l}Conv.\end{tabular}}}}%
    \put(0.34949761,0.44047561){\color[rgb]{0.12941176,0.12941176,0.12941176}\makebox(0,0)[lt]{\lineheight{1.25}\smash{\begin{tabular}[t]{l}Lit.\end{tabular}}}}%
    \put(0.45664031,0.44047561){\color[rgb]{0.12941176,0.12941176,0.12941176}\makebox(0,0)[lt]{\lineheight{1.25}\smash{\begin{tabular}[t]{l}MIPTEMS\end{tabular}}}}%
    \put(0,0){\includegraphics[width=\unitlength,page=25]{Abb_6.pdf}}%
    \put(0.61619708,0.44047055){\color[rgb]{0.12941176,0.12941176,0.12941176}\makebox(0,0)[lt]{\lineheight{1.25}\smash{\begin{tabular}[t]{l}Reference\end{tabular}}}}%
    \put(0.76425734,0.44059692){\color[rgb]{0.12941176,0.12941176,0.12941176}\makebox(0,0)[lt]{\lineheight{1.25}\smash{\begin{tabular}[t]{l}Constraints\end{tabular}}}}%
  \end{picture}%
\endgroup%

%% file: figures/Abb_7.pdf_tex
\begingroup%
  \makeatletter%
  \providecommand\color[2][]{%
    \errmessage{(Inkscape) Color is used for the text in Inkscape, but the package 'color.sty' is not loaded}%
    \renewcommand\color[2][]{}%
  }%
  \providecommand\transparent[1]{%
    \errmessage{(Inkscape) Transparency is used (non-zero) for the text in Inkscape, but the package 'transparent.sty' is not loaded}%
    \renewcommand\transparent[1]{}%
  }%
  \providecommand\rotatebox[2]{#2}%
  \newcommand*\fsize{\dimexpr\f@size pt\relax}%
  \newcommand*\lineheight[1]{\fontsize{\fsize}{#1\fsize}\selectfont}%
  \ifx\svgwidth\undefined%
    \setlength{\unitlength}{483.00094004bp}%
    \ifx\svgscale\undefined%
      \relax%
    \else%
      \setlength{\unitlength}{\unitlength * \real{\svgscale}}%
    \fi%
  \else%
    \setlength{\unitlength}{\svgwidth}%
  \fi%
  \global\let\svgwidth\undefined%
  \global\let\svgscale\undefined%
  \makeatother%
  \begin{picture}(1,0.46997862)%
    \lineheight{1}%
    \setlength\tabcolsep{0pt}%
    \put(0,0){\includegraphics[width=\unitlength,page=1]{Abb_7.pdf}}%
    \put(0.19628711,0.39855016){\color[rgb]{0.12941176,0.12941176,0.12941176}\makebox(0,0)[t]{\lineheight{1.25}\smash{\begin{tabular}[t]{c}\textbf{EMS}\end{tabular}}}}%
    \put(0,0){\includegraphics[width=\unitlength,page=2]{Abb_7.pdf}}%
    \put(0.19568297,0.01397516){\color[rgb]{0.12941176,0.12941176,0.12941176}\makebox(0,0)[t]{\lineheight{1.25}\smash{\begin{tabular}[t]{c}$t$ / s\end{tabular}}}}%
    \put(0,0){\includegraphics[width=\unitlength,page=3]{Abb_7.pdf}}%
    \put(0.08351896,0.04089023){\color[rgb]{0.12941176,0.12941176,0.12941176}\makebox(0,0)[t]{\lineheight{1.25}\smash{\begin{tabular}[t]{c}1000\end{tabular}}}}%
    \put(0.19532004,0.04089023){\color[rgb]{0.12941176,0.12941176,0.12941176}\makebox(0,0)[t]{\lineheight{1.25}\smash{\begin{tabular}[t]{c}1500\end{tabular}}}}%
    \put(0.30794502,0.04089023){\color[rgb]{0.12941176,0.12941176,0.12941176}\makebox(0,0)[t]{\lineheight{1.25}\smash{\begin{tabular}[t]{c}2000\end{tabular}}}}%
    \put(0.02898622,0.12190032){\color[rgb]{0.12941176,0.12941176,0.12941176}\rotatebox{90}{\makebox(0,0)[t]{\lineheight{1.25}\smash{\begin{tabular}[t]{c}$P_\mathrm{FC}$ / kW\end{tabular}}}}}%
    \put(0,0){\includegraphics[width=\unitlength,page=4]{Abb_7.pdf}}%
    \put(0.07526267,0.06971006){\color[rgb]{0.12941176,0.12941176,0.12941176}\makebox(0,0)[rt]{\lineheight{1.25}\smash{\begin{tabular}[t]{r}20\end{tabular}}}}%
    \put(0.07500994,0.09342638){\color[rgb]{0.12941176,0.12941176,0.12941176}\makebox(0,0)[rt]{\lineheight{1.25}\smash{\begin{tabular}[t]{r}50\end{tabular}}}}%
    \put(0.07503016,0.11714271){\color[rgb]{0.12941176,0.12941176,0.12941176}\makebox(0,0)[rt]{\lineheight{1.25}\smash{\begin{tabular}[t]{r}80\end{tabular}}}}%
    \put(0.074276,0.14085696){\color[rgb]{0.12941176,0.12941176,0.12941176}\makebox(0,0)[rt]{\lineheight{1.25}\smash{\begin{tabular}[t]{r}110\end{tabular}}}}%
    \put(0.07425982,0.16457328){\color[rgb]{0.12941176,0.12941176,0.12941176}\makebox(0,0)[rt]{\lineheight{1.25}\smash{\begin{tabular}[t]{r}140\end{tabular}}}}%
    \put(0,0){\includegraphics[width=\unitlength,page=5]{Abb_7.pdf}}%
    \put(0.19466193,0.18581755){\color[rgb]{0.12941176,0.12941176,0.12941176}\makebox(0,0)[t]{\lineheight{1.25}\smash{\begin{tabular}[t]{c}FC Stack Power\end{tabular}}}}%
    \put(0,0){\includegraphics[width=\unitlength,page=6]{Abb_7.pdf}}%
    \put(0.15322888,0.08033777){\color[rgb]{0.12941176,0.12941176,0.12941176}\makebox(0,0)[lt]{\lineheight{1.25}\smash{\begin{tabular}[t]{l}FC1\end{tabular}}}}%
    \put(0.26086994,0.08033777){\color[rgb]{0.12941176,0.12941176,0.12941176}\makebox(0,0)[lt]{\lineheight{1.25}\smash{\begin{tabular}[t]{l}FC2\end{tabular}}}}%
    \put(0,0){\includegraphics[width=\unitlength,page=7]{Abb_7.pdf}}%
    \put(0.08298381,0.22101419){\color[rgb]{0.12941176,0.12941176,0.12941176}\makebox(0,0)[t]{\lineheight{1.25}\smash{\begin{tabular}[t]{c}1000\end{tabular}}}}%
    \put(0.19532004,0.22101419){\color[rgb]{0.12941176,0.12941176,0.12941176}\makebox(0,0)[t]{\lineheight{1.25}\smash{\begin{tabular}[t]{c}1500\end{tabular}}}}%
    \put(0.30794502,0.22101419){\color[rgb]{0.12941176,0.12941176,0.12941176}\makebox(0,0)[t]{\lineheight{1.25}\smash{\begin{tabular}[t]{c}2000\end{tabular}}}}%
    \put(0.0351974,0.30223152){\color[rgb]{0.12941176,0.12941176,0.12941176}\rotatebox{90}{\makebox(0,0)[t]{\lineheight{1.25}\smash{\begin{tabular}[t]{c}$\mathrm{SoC}$ / -\end{tabular}}}}}%
    \put(0,0){\includegraphics[width=\unitlength,page=8]{Abb_7.pdf}}%
    \put(0.07460152,0.2545276){\color[rgb]{0.12941176,0.12941176,0.12941176}\makebox(0,0)[rt]{\lineheight{1.25}\smash{\begin{tabular}[t]{r}0.3\end{tabular}}}}%
    \put(0.07471272,0.2817025){\color[rgb]{0.12941176,0.12941176,0.12941176}\makebox(0,0)[rt]{\lineheight{1.25}\smash{\begin{tabular}[t]{r}0.5\end{tabular}}}}%
    \put(0.07460152,0.30887638){\color[rgb]{0.12941176,0.12941176,0.12941176}\makebox(0,0)[rt]{\lineheight{1.25}\smash{\begin{tabular}[t]{r}0.7\end{tabular}}}}%
    \put(0.07463185,0.33605025){\color[rgb]{0.12941176,0.12941176,0.12941176}\makebox(0,0)[rt]{\lineheight{1.25}\smash{\begin{tabular}[t]{r}0.9\end{tabular}}}}%
    \put(0,0){\includegraphics[width=\unitlength,page=9]{Abb_7.pdf}}%
    \put(0.19530387,0.36594151){\color[rgb]{0.12941176,0.12941176,0.12941176}\makebox(0,0)[t]{\lineheight{1.25}\smash{\begin{tabular}[t]{c}Battery SoC\end{tabular}}}}%
    \put(0,0){\includegraphics[width=\unitlength,page=10]{Abb_7.pdf}}%
    \put(0.67341948,0.39855016){\color[rgb]{0.12941176,0.12941176,0.12941176}\makebox(0,0)[t]{\lineheight{1.25}\smash{\begin{tabular}[t]{c}\textbf{TMS}\end{tabular}}}}%
    \put(0,0){\includegraphics[width=\unitlength,page=11]{Abb_7.pdf}}%
    \put(0.51400548,0.01397516){\color[rgb]{0.12941176,0.12941176,0.12941176}\makebox(0,0)[t]{\lineheight{1.25}\smash{\begin{tabular}[t]{c}$t$ / s\end{tabular}}}}%
    \put(0,0){\includegraphics[width=\unitlength,page=12]{Abb_7.pdf}}%
    \put(0.40184147,0.04089023){\color[rgb]{0.12941176,0.12941176,0.12941176}\makebox(0,0)[t]{\lineheight{1.25}\smash{\begin{tabular}[t]{c}1000\end{tabular}}}}%
    \put(0.51364255,0.04089023){\color[rgb]{0.12941176,0.12941176,0.12941176}\makebox(0,0)[t]{\lineheight{1.25}\smash{\begin{tabular}[t]{c}1500\end{tabular}}}}%
    \put(0.62626754,0.04089023){\color[rgb]{0.12941176,0.12941176,0.12941176}\makebox(0,0)[t]{\lineheight{1.25}\smash{\begin{tabular}[t]{c}2000\end{tabular}}}}%
    \put(0.37060063,0.12249677){\color[rgb]{0.12941176,0.12941176,0.12941176}\rotatebox{90}{\makebox(0,0)[t]{\lineheight{1.25}\smash{\begin{tabular}[t]{c}$n_\mathrm{fan}$ / 1000/min\end{tabular}}}}}%
    \put(0,0){\includegraphics[width=\unitlength,page=13]{Abb_7.pdf}}%
    \put(0.39273802,0.06081774){\color[rgb]{0.12941176,0.12941176,0.12941176}\makebox(0,0)[rt]{\lineheight{1.25}\smash{\begin{tabular}[t]{r}0\end{tabular}}}}%
    \put(0.39554841,0.09704957){\color[rgb]{0.12941176,0.12941176,0.12941176}\makebox(0,0)[rt]{\lineheight{1.25}\smash{\begin{tabular}[t]{r}1\end{tabular}}}}%
    \put(0.39283912,0.1332814){\color[rgb]{0.12941176,0.12941176,0.12941176}\makebox(0,0)[rt]{\lineheight{1.25}\smash{\begin{tabular}[t]{r}2\end{tabular}}}}%
    \put(0.39272792,0.16951323){\color[rgb]{0.12941176,0.12941176,0.12941176}\makebox(0,0)[rt]{\lineheight{1.25}\smash{\begin{tabular}[t]{r}3\end{tabular}}}}%
    \put(0,0){\includegraphics[width=\unitlength,page=14]{Abb_7.pdf}}%
    \put(0.51387406,0.18581755){\color[rgb]{0.12941176,0.12941176,0.12941176}\makebox(0,0)[t]{\lineheight{1.25}\smash{\begin{tabular}[t]{c}Fan Speed\end{tabular}}}}%
    \put(0,0){\includegraphics[width=\unitlength,page=15]{Abb_7.pdf}}%
    \put(0.8315516,0.01397516){\color[rgb]{0.12941176,0.12941176,0.12941176}\makebox(0,0)[t]{\lineheight{1.25}\smash{\begin{tabular}[t]{c}$t$ / s\end{tabular}}}}%
    \put(0,0){\includegraphics[width=\unitlength,page=16]{Abb_7.pdf}}%
    \put(0.71861119,0.04089023){\color[rgb]{0.12941176,0.12941176,0.12941176}\makebox(0,0)[t]{\lineheight{1.25}\smash{\begin{tabular}[t]{c}1000\end{tabular}}}}%
    \put(0.83118866,0.04089023){\color[rgb]{0.12941176,0.12941176,0.12941176}\makebox(0,0)[t]{\lineheight{1.25}\smash{\begin{tabular}[t]{c}1500\end{tabular}}}}%
    \put(0.9440343,0.04089023){\color[rgb]{0.12941176,0.12941176,0.12941176}\makebox(0,0)[t]{\lineheight{1.25}\smash{\begin{tabular}[t]{c}2000\end{tabular}}}}%
    \put(0.6765008,0.12137817){\color[rgb]{0.12941176,0.12941176,0.12941176}\rotatebox{90}{\makebox(0,0)[t]{\lineheight{1.25}\smash{\begin{tabular}[t]{c}$\dot{m}_\mathrm{pump}$ / kg/s\end{tabular}}}}}%
    \put(0,0){\includegraphics[width=\unitlength,page=17]{Abb_7.pdf}}%
    \put(0.7094572,0.06575769){\color[rgb]{0.12941176,0.12941176,0.12941176}\makebox(0,0)[rt]{\lineheight{1.25}\smash{\begin{tabular}[t]{r}0\end{tabular}}}}%
    \put(0.70960884,0.08552163){\color[rgb]{0.12941176,0.12941176,0.12941176}\makebox(0,0)[rt]{\lineheight{1.25}\smash{\begin{tabular}[t]{r}2\end{tabular}}}}%
    \put(0.71004354,0.10528351){\color[rgb]{0.12941176,0.12941176,0.12941176}\makebox(0,0)[rt]{\lineheight{1.25}\smash{\begin{tabular}[t]{r}4\end{tabular}}}}%
    \put(0.70957851,0.12504746){\color[rgb]{0.12941176,0.12941176,0.12941176}\makebox(0,0)[rt]{\lineheight{1.25}\smash{\begin{tabular}[t]{r}6\end{tabular}}}}%
    \put(0.70955829,0.14480933){\color[rgb]{0.12941176,0.12941176,0.12941176}\makebox(0,0)[rt]{\lineheight{1.25}\smash{\begin{tabular}[t]{r}8\end{tabular}}}}%
    \put(0.70870708,0.16457328){\color[rgb]{0.12941176,0.12941176,0.12941176}\makebox(0,0)[rt]{\lineheight{1.25}\smash{\begin{tabular}[t]{r}10\end{tabular}}}}%
    \put(0,0){\includegraphics[width=\unitlength,page=18]{Abb_7.pdf}}%
    \put(0.83108657,0.18581755){\color[rgb]{0.12941176,0.12941176,0.12941176}\makebox(0,0)[t]{\lineheight{1.25}\smash{\begin{tabular}[t]{c}Coolant Mass Flow\end{tabular}}}}%
    \put(0,0){\includegraphics[width=\unitlength,page=19]{Abb_7.pdf}}%
    \put(0.40184147,0.22101419){\color[rgb]{0.12941176,0.12941176,0.12941176}\makebox(0,0)[t]{\lineheight{1.25}\smash{\begin{tabular}[t]{c}1000\end{tabular}}}}%
    \put(0.51364255,0.22101419){\color[rgb]{0.12941176,0.12941176,0.12941176}\makebox(0,0)[t]{\lineheight{1.25}\smash{\begin{tabular}[t]{c}1500\end{tabular}}}}%
    \put(0.62626754,0.22101419){\color[rgb]{0.12941176,0.12941176,0.12941176}\makebox(0,0)[t]{\lineheight{1.25}\smash{\begin{tabular}[t]{c}2000\end{tabular}}}}%
    \put(0.35973108,0.30192823){\color[rgb]{0.12941176,0.12941176,0.12941176}\rotatebox{90}{\makebox(0,0)[t]{\lineheight{1.25}\smash{\begin{tabular}[t]{c}$\Delta T_\mathrm{FC}$ / K\end{tabular}}}}}%
    \put(0,0){\includegraphics[width=\unitlength,page=20]{Abb_7.pdf}}%
    \put(0.39268748,0.2409417){\color[rgb]{0.12941176,0.12941176,0.12941176}\makebox(0,0)[rt]{\lineheight{1.25}\smash{\begin{tabular}[t]{r}0\end{tabular}}}}%
    \put(0.39284923,0.26811557){\color[rgb]{0.12941176,0.12941176,0.12941176}\makebox(0,0)[rt]{\lineheight{1.25}\smash{\begin{tabular}[t]{r}5\end{tabular}}}}%
    \put(0.39193737,0.29528944){\color[rgb]{0.12941176,0.12941176,0.12941176}\makebox(0,0)[rt]{\lineheight{1.25}\smash{\begin{tabular}[t]{r}10\end{tabular}}}}%
    \put(0.39209911,0.32246331){\color[rgb]{0.12941176,0.12941176,0.12941176}\makebox(0,0)[rt]{\lineheight{1.25}\smash{\begin{tabular}[t]{r}15\end{tabular}}}}%
    \put(0.39358518,0.34963719){\color[rgb]{0.12941176,0.12941176,0.12941176}\makebox(0,0)[rt]{\lineheight{1.25}\smash{\begin{tabular}[t]{r}20\end{tabular}}}}%
    \put(0,0){\includegraphics[width=\unitlength,page=21]{Abb_7.pdf}}%
    \put(0.51387407,0.36594151){\color[rgb]{0.12941176,0.12941176,0.12941176}\makebox(0,0)[t]{\lineheight{1.25}\smash{\begin{tabular}[t]{c}FC Temperature Spread\end{tabular}}}}%
    \put(0,0){\includegraphics[width=\unitlength,page=22]{Abb_7.pdf}}%
    \put(0.71861119,0.22101419){\color[rgb]{0.12941176,0.12941176,0.12941176}\makebox(0,0)[t]{\lineheight{1.25}\smash{\begin{tabular}[t]{c}1000\end{tabular}}}}%
    \put(0.83118866,0.22101419){\color[rgb]{0.12941176,0.12941176,0.12941176}\makebox(0,0)[t]{\lineheight{1.25}\smash{\begin{tabular}[t]{c}1500\end{tabular}}}}%
    \put(0.9440343,0.22101419){\color[rgb]{0.12941176,0.12941176,0.12941176}\makebox(0,0)[t]{\lineheight{1.25}\smash{\begin{tabular}[t]{c}2000\end{tabular}}}}%
    \put(0.6765008,0.30153903){\color[rgb]{0.12941176,0.12941176,0.12941176}\rotatebox{90}{\makebox(0,0)[t]{\lineheight{1.25}\smash{\begin{tabular}[t]{c}$T_\mathrm{FC,in}$ / °C\end{tabular}}}}}%
    \put(0,0){\includegraphics[width=\unitlength,page=23]{Abb_7.pdf}}%
    \put(0.71010217,0.2409417){\color[rgb]{0.12941176,0.12941176,0.12941176}\makebox(0,0)[rt]{\lineheight{1.25}\smash{\begin{tabular}[t]{r}50\end{tabular}}}}%
    \put(0.71018305,0.27717353){\color[rgb]{0.12941176,0.12941176,0.12941176}\makebox(0,0)[rt]{\lineheight{1.25}\smash{\begin{tabular}[t]{r}60\end{tabular}}}}%
    \put(0.70998086,0.31340536){\color[rgb]{0.12941176,0.12941176,0.12941176}\makebox(0,0)[rt]{\lineheight{1.25}\smash{\begin{tabular}[t]{r}70\end{tabular}}}}%
    \put(0.71012239,0.34963719){\color[rgb]{0.12941176,0.12941176,0.12941176}\makebox(0,0)[rt]{\lineheight{1.25}\smash{\begin{tabular}[t]{r}80\end{tabular}}}}%
    \put(0,0){\includegraphics[width=\unitlength,page=24]{Abb_7.pdf}}%
    \put(0.83110173,0.36594151){\color[rgb]{0.12941176,0.12941176,0.12941176}\makebox(0,0)[t]{\lineheight{1.25}\smash{\begin{tabular}[t]{c}FC Inlet Temperature\end{tabular}}}}%
    \put(0,0){\includegraphics[width=\unitlength,page=25]{Abb_7.pdf}}%
    \put(0.21751013,0.44047556){\color[rgb]{0.12941176,0.12941176,0.12941176}\makebox(0,0)[lt]{\lineheight{1.25}\smash{\begin{tabular}[t]{l}Conv.\end{tabular}}}}%
    \put(0.34949751,0.44047556){\color[rgb]{0.12941176,0.12941176,0.12941176}\makebox(0,0)[lt]{\lineheight{1.25}\smash{\begin{tabular}[t]{l}Lit.\end{tabular}}}}%
    \put(0.45664021,0.44047556){\color[rgb]{0.12941176,0.12941176,0.12941176}\makebox(0,0)[lt]{\lineheight{1.25}\smash{\begin{tabular}[t]{l}MIPTEMS\end{tabular}}}}%
    \put(0,0){\includegraphics[width=\unitlength,page=26]{Abb_7.pdf}}%
    \put(0.61619697,0.44047051){\color[rgb]{0.12941176,0.12941176,0.12941176}\makebox(0,0)[lt]{\lineheight{1.25}\smash{\begin{tabular}[t]{l}Reference\end{tabular}}}}%
    \put(0.76425723,0.44059688){\color[rgb]{0.12941176,0.12941176,0.12941176}\makebox(0,0)[lt]{\lineheight{1.25}\smash{\begin{tabular}[t]{l}Constraints\end{tabular}}}}%
  \end{picture}%
\endgroup%

%% file: figures/Abb_8a.pdf_tex
\begingroup%
  \makeatletter%
  \providecommand\color[2][]{%
    \errmessage{(Inkscape) Color is used for the text in Inkscape, but the package 'color.sty' is not loaded}%
    \renewcommand\color[2][]{}%
  }%
  \providecommand\transparent[1]{%
    \errmessage{(Inkscape) Transparency is used (non-zero) for the text in Inkscape, but the package 'transparent.sty' is not loaded}%
    \renewcommand\transparent[1]{}%
  }%
  \providecommand\rotatebox[2]{#2}%
  \newcommand*\fsize{\dimexpr\f@size pt\relax}%
  \newcommand*\lineheight[1]{\fontsize{\fsize}{#1\fsize}\selectfont}%
  \ifx\svgwidth\undefined%
    \setlength{\unitlength}{233.24993224bp}%
    \ifx\svgscale\undefined%
      \relax%
    \else%
      \setlength{\unitlength}{\unitlength * \real{\svgscale}}%
    \fi%
  \else%
    \setlength{\unitlength}{\svgwidth}%
  \fi%
  \global\let\svgwidth\undefined%
  \global\let\svgscale\undefined%
  \makeatother%
  \begin{picture}(1,0.86477219)%
    \lineheight{1}%
    \setlength\tabcolsep{0pt}%
    \put(0,0){\includegraphics[width=\unitlength,page=1]{Abb_8a.pdf}}%
    \put(0.23018879,0.11018618){\color[rgb]{0,0,0}\makebox(0,0)[t]{\lineheight{1.25}\smash{\begin{tabular}[t]{c}0.25\end{tabular}}}}%
    \put(0.39647105,0.11018618){\color[rgb]{0,0,0}\makebox(0,0)[t]{\lineheight{1.25}\smash{\begin{tabular}[t]{c}0.5\end{tabular}}}}%
    \put(0.55856551,0.11018618){\color[rgb]{0,0,0}\makebox(0,0)[t]{\lineheight{1.25}\smash{\begin{tabular}[t]{c}1\end{tabular}}}}%
    \put(0.7299136,0.11018618){\color[rgb]{0,0,0}\makebox(0,0)[t]{\lineheight{1.25}\smash{\begin{tabular}[t]{c}2\end{tabular}}}}%
    \put(0.89756739,0.11018618){\color[rgb]{0,0,0}\makebox(0,0)[t]{\lineheight{1.25}\smash{\begin{tabular}[t]{c}4\end{tabular}}}}%
    \put(0.55092156,0.05445199){\color[rgb]{0,0,0}\makebox(0,0)[t]{\lineheight{1.25}\smash{\begin{tabular}[t]{c}$\rho_\mathrm{EMS}$ / -\end{tabular}}}}%
    \put(0,0){\includegraphics[width=\unitlength,page=2]{Abb_8a.pdf}}%
    \put(0.17135587,0.15145092){\color[rgb]{0,0,0}\makebox(0,0)[rt]{\lineheight{1.25}\smash{\begin{tabular}[t]{r}-100\end{tabular}}}}%
    \put(0.16685089,0.2933073){\color[rgb]{0,0,0}\makebox(0,0)[rt]{\lineheight{1.25}\smash{\begin{tabular}[t]{r}0\end{tabular}}}}%
    \put(0.16663319,0.43516583){\color[rgb]{0,0,0}\makebox(0,0)[rt]{\lineheight{1.25}\smash{\begin{tabular}[t]{r}100\end{tabular}}}}%
    \put(0.1700454,0.57702307){\color[rgb]{0,0,0}\makebox(0,0)[rt]{\lineheight{1.25}\smash{\begin{tabular}[t]{r}200\end{tabular}}}}%
    \put(0.06002144,0.41196595){\color[rgb]{0,0,0}\rotatebox{90}{\makebox(0,0)[t]{\lineheight{1.25}\smash{\begin{tabular}[t]{c}Change relative to $\rho = 1$ / \si{\percent} \end{tabular}}}}}%
    \put(0,0){\includegraphics[width=\unitlength,page=3]{Abb_8a.pdf}}%
    \put(0.18880151,0.33223129){\color[rgb]{0,0.32941176,0.62352941}\makebox(0,0)[lt]{\lineheight{1.25}\smash{\begin{tabular}[t]{l}\plotpercent{-\SI{3.38}{\percent}}\end{tabular}}}}%
    \put(0.40214615,0.25003622){\color[rgb]{0,0.32941176,0.62352941}\makebox(0,0)[t]{\lineheight{1.25}\smash{\begin{tabular}[t]{c}\plotpercent{-\SI{2.39}{\percent}}\end{tabular}}}}%
    \put(0.73049258,0.34187091){\color[rgb]{0,0.32941176,0.62352941}\makebox(0,0)[t]{\lineheight{1.25}\smash{\begin{tabular}[t]{c}\plotpercent{+\SI{1.80}{\percent}}\end{tabular}}}}%
    \put(0.94198069,0.26484912){\color[rgb]{0,0.32941176,0.62352941}\makebox(0,0)[rt]{\lineheight{1.25}\smash{\begin{tabular}[t]{r}\plotpercent{+\SI{7.50}{\percent}}\end{tabular}}}}%
    \put(0.26951038,0.59256005){\color[rgb]{0.96470588,0.65882353,0}\makebox(0,0)[lt]{\lineheight{1.25}\smash{\begin{tabular}[t]{l}\plotpercent{+\SI{202.10}{\percent}}\end{tabular}}}}%
    \put(0.43347839,0.43143477){\color[rgb]{0.96470588,0.65882353,0}\makebox(0,0)[lt]{\lineheight{1.25}\smash{\begin{tabular}[t]{l}\plotpercent{+\SI{88.67}{\percent}}\end{tabular}}}}%
    \put(0.69882297,0.2174183){\color[rgb]{0.96470588,0.65882353,0}\makebox(0,0)[rt]{\lineheight{1.25}\smash{\begin{tabular}[t]{r}\plotpercent{-\SI{38.89}{\percent}}\end{tabular}}}}%
    \put(0.87277419,0.17664938){\color[rgb]{0.96470588,0.65882353,0}\makebox(0,0)[rt]{\lineheight{1.25}\smash{\begin{tabular}[t]{r}\plotpercent{-\SI{60.99}{\percent}}\end{tabular}}}}%
    \put(0,0){\includegraphics[width=\unitlength,page=4]{Abb_8a.pdf}}%
    \put(0.18328898,0.81890581){\color[rgb]{0,0,0}\makebox(0,0)[lt]{\lineheight{1.25}\smash{\begin{tabular}[t]{l}$m_\mathrm{H_2}^\mathrm{corr}$\end{tabular}}}}%
    \put(0.69775844,0.81890581){\color[rgb]{0,0,0}\makebox(0,0)[lt]{\lineheight{1.25}\smash{\begin{tabular}[t]{l}MAE(SoC)\end{tabular}}}}%
    \put(0.18328898,0.76514632){\color[rgb]{0,0,0}\makebox(0,0)[lt]{\lineheight{1.25}\smash{\begin{tabular}[t]{l}$T_\mathrm{FC,max}>\SI{87}{\celsius}$\end{tabular}}}}%
    \put(0,0){\includegraphics[width=\unitlength,page=5]{Abb_8a.pdf}}%
  \end{picture}%
\endgroup%

%% file: figures/Abb_8b.pdf_tex
\begingroup%
  \makeatletter%
  \providecommand\color[2][]{%
    \errmessage{(Inkscape) Color is used for the text in Inkscape, but the package 'color.sty' is not loaded}%
    \renewcommand\color[2][]{}%
  }%
  \providecommand\transparent[1]{%
    \errmessage{(Inkscape) Transparency is used (non-zero) for the text in Inkscape, but the package 'transparent.sty' is not loaded}%
    \renewcommand\transparent[1]{}%
  }%
  \providecommand\rotatebox[2]{#2}%
  \newcommand*\fsize{\dimexpr\f@size pt\relax}%
  \newcommand*\lineheight[1]{\fontsize{\fsize}{#1\fsize}\selectfont}%
  \ifx\svgwidth\undefined%
    \setlength{\unitlength}{233.26558992bp}%
    \ifx\svgscale\undefined%
      \relax%
    \else%
      \setlength{\unitlength}{\unitlength * \real{\svgscale}}%
    \fi%
  \else%
    \setlength{\unitlength}{\svgwidth}%
  \fi%
  \global\let\svgwidth\undefined%
  \global\let\svgscale\undefined%
  \makeatother%
  \begin{picture}(1,0.86479165)%
    \lineheight{1}%
    \setlength\tabcolsep{0pt}%
    \put(0,0){\includegraphics[width=\unitlength,page=1]{Abb_8b.pdf}}%
    \put(0.20923314,0.11039399){\color[rgb]{0,0,0}\makebox(0,0)[t]{\lineheight{1.25}\smash{\begin{tabular}[t]{c}0.25\end{tabular}}}}%
    \put(0.38047668,0.11039399){\color[rgb]{0,0,0}\makebox(0,0)[t]{\lineheight{1.25}\smash{\begin{tabular}[t]{c}0.5\end{tabular}}}}%
    \put(0.54753274,0.11039399){\color[rgb]{0,0,0}\makebox(0,0)[t]{\lineheight{1.25}\smash{\begin{tabular}[t]{c}1\end{tabular}}}}%
    \put(0.72409626,0.11039399){\color[rgb]{0,0,0}\makebox(0,0)[t]{\lineheight{1.25}\smash{\begin{tabular}[t]{c}2\end{tabular}}}}%
    \put(0.89619228,0.11039399){\color[rgb]{0,0,0}\makebox(0,0)[t]{\lineheight{1.25}\smash{\begin{tabular}[t]{c}4\end{tabular}}}}%
    \put(0,0){\includegraphics[width=\unitlength,page=2]{Abb_8b.pdf}}%
    \put(0.14776029,0.15165596){\color[rgb]{0,0,0}\makebox(0,0)[rt]{\lineheight{1.25}\smash{\begin{tabular}[t]{r}-40\end{tabular}}}}%
    \put(0.14776029,0.23203642){\color[rgb]{0,0,0}\makebox(0,0)[rt]{\lineheight{1.25}\smash{\begin{tabular}[t]{r}-20\end{tabular}}}}%
    \put(0.14459112,0.31241688){\color[rgb]{0,0,0}\makebox(0,0)[rt]{\lineheight{1.25}\smash{\begin{tabular}[t]{r}0\end{tabular}}}}%
    \put(0.14644992,0.39279734){\color[rgb]{0,0,0}\makebox(0,0)[rt]{\lineheight{1.25}\smash{\begin{tabular}[t]{r}20\end{tabular}}}}%
    \put(0.14716162,0.47317784){\color[rgb]{0,0,0}\makebox(0,0)[rt]{\lineheight{1.25}\smash{\begin{tabular}[t]{r}40\end{tabular}}}}%
    \put(0.14609407,0.55355831){\color[rgb]{0,0,0}\makebox(0,0)[rt]{\lineheight{1.25}\smash{\begin{tabular}[t]{r}60\end{tabular}}}}%
    \put(0.14596848,0.63393877){\color[rgb]{0,0,0}\makebox(0,0)[rt]{\lineheight{1.25}\smash{\begin{tabular}[t]{r}80\end{tabular}}}}%
    \put(0.06027536,0.41215357){\color[rgb]{0,0,0}\rotatebox{90}{\makebox(0,0)[t]{\lineheight{1.25}\smash{\begin{tabular}[t]{c}Change relative to $\rho = 1$ / \si{\percent} \end{tabular}}}}}%
    \put(0,0){\includegraphics[width=\unitlength,page=3]{Abb_8b.pdf}}%
    \put(0.16524366,0.28322913){\color[rgb]{0,0.32941176,0.62352941}\makebox(0,0)[lt]{\lineheight{1.25}\smash{\begin{tabular}[t]{l}\plotpercent{-\SI{21.62}{\percent}}\end{tabular}}}}%
    \put(0.38058317,0.21164549){\color[rgb]{0,0.32941176,0.62352941}\makebox(0,0)[t]{\lineheight{1.25}\smash{\begin{tabular}[t]{c}\plotpercent{-\SI{11.83}{\percent}}\end{tabular}}}}%
    \put(0.72687922,0.38425343){\color[rgb]{0,0.32941176,0.62352941}\makebox(0,0)[t]{\lineheight{1.25}\smash{\begin{tabular}[t]{c}\plotpercent{+\SI{6.11}{\percent}}\end{tabular}}}}%
    \put(0.94283651,0.31449176){\color[rgb]{0,0.32941176,0.62352941}\makebox(0,0)[rt]{\lineheight{1.25}\smash{\begin{tabular}[t]{r}\plotpercent{+\SI{13.96}{\percent}}\end{tabular}}}}%
    \put(0.16443986,0.40540314){\color[rgb]{0.96470588,0.65882353,0}\makebox(0,0)[lt]{\lineheight{1.25}\smash{\begin{tabular}[t]{l}\plotpercent{+\SI{13.18}{\percent}}\end{tabular}}}}%
    \put(0.43718075,0.3702608){\color[rgb]{0.96470588,0.65882353,0}\makebox(0,0)[t]{\lineheight{1.25}\smash{\begin{tabular}[t]{c}\plotpercent{+\SI{5.43}{\percent}}\end{tabular}}}}%
    \put(0.73000967,0.26775535){\color[rgb]{0.96470588,0.65882353,0}\makebox(0,0)[lt]{\lineheight{1.25}\smash{\begin{tabular}[t]{l}\plotpercent{-\SI{4.07}{\percent}}\end{tabular}}}}%
    \put(0.94203271,0.46635042){\color[rgb]{0.96470588,0.65882353,0}\makebox(0,0)[rt]{\lineheight{1.25}\smash{\begin{tabular}[t]{r}\plotpercent{+\SI{27.34}{\percent}}\end{tabular}}}}%
    \put(0.24241868,0.57042716){\color[rgb]{0.34117647,0.67058824,0.15294118}\makebox(0,0)[lt]{\lineheight{1.25}\smash{\begin{tabular}[t]{l}\plotpercent{+\SI{61.24}{\percent}}\end{tabular}}}}%
    \put(0.40760987,0.42863035){\color[rgb]{0.34117647,0.67058824,0.15294118}\makebox(0,0)[lt]{\lineheight{1.25}\smash{\begin{tabular}[t]{l}\plotpercent{+\SI{24.26}{\percent}}\end{tabular}}}}%
    \put(0.60029905,0.22585652){\color[rgb]{0.34117647,0.67058824,0.15294118}\makebox(0,0)[t]{\lineheight{1.25}\smash{\begin{tabular}[t]{c}\plotpercent{-\SI{22.71}{\percent}}\end{tabular}}}}%
    \put(0.94296032,0.17691335){\color[rgb]{0.34117647,0.67058824,0.15294118}\makebox(0,0)[rt]{\lineheight{1.25}\smash{\begin{tabular}[t]{r}\plotpercent{-\SI{24.89}{\percent}}\end{tabular}}}}%
    \put(0,0){\includegraphics[width=\unitlength,page=4]{Abb_8b.pdf}}%
    \put(0.18489135,0.81907656){\color[rgb]{0,0,0}\makebox(0,0)[lt]{\lineheight{1.25}\smash{\begin{tabular}[t]{l}$E_\mathrm{aux}^\mathrm{th}$\end{tabular}}}}%
    \put(0.60150382,0.81907656){\color[rgb]{0,0,0}\makebox(0,0)[lt]{\lineheight{1.25}\smash{\begin{tabular}[t]{l}MAE($\Delta T_\mathrm{FC}$)\end{tabular}}}}%
    \put(0.18510068,0.76646149){\color[rgb]{0,0,0}\makebox(0,0)[lt]{\lineheight{1.25}\smash{\begin{tabular}[t]{l}MAE($T_\mathrm{FC,in}$)\end{tabular}}}}%
    \put(0.60150382,0.76646149){\color[rgb]{0,0,0}\makebox(0,0)[lt]{\lineheight{1.25}\smash{\begin{tabular}[t]{l}$T_\mathrm{FC,max}>\SI{87}{\celsius}$\end{tabular}}}}%
    \put(0,0){\includegraphics[width=\unitlength,page=5]{Abb_8b.pdf}}%
    \put(0.55318133,0.05466354){\color[rgb]{0,0,0}\makebox(0,0)[t]{\lineheight{1.25}\smash{\begin{tabular}[t]{c}$\rho_\mathrm{TMS}$ / -\end{tabular}}}}%
  \end{picture}%
\endgroup%